# Human–LLM Boundaries in Business Application Generation: How LLMs Fill Decisions the Specification Leaves Open

Yuya Tsujimoto

Amazon Web Services Japan G.K.

## Abstract

An LLM-generated business application can run and satisfy its contract and still implement the wrong business policy. Rather than measuring a minimum of human intervention, this paper describes the conditions under which human contributions changed outcomes. Deterministic contract-derived checks without LLM judges separate technical fit from intent fit, and a failure taxonomy distinguishes undecided policies from decided but unpresented ones. With a binary policy missing, technical fit stayed at 64/64 while intent fit was 32/64, and presenting the owner’s selection restored intent fit in every case; an application passed only when the model’s default coincided with the adopted option (preregistered). Delivering the same decided information differently left quality mostly at the ceiling and changed token counts: section retrieval used more tokens than full text for short documents and fewer for long ones, because each extra call resends the instructions and history. When two readings remained open, the model declared the decision undetermined yet implemented a provisional value, in 19 of 20 initially failing series of a preregistered replication. The value followed presentation order (48/48 for list order), knowledge-graph serialization order, or short notes and relations marked as not binding, although the documents never defined their weight. Reasons often named the determinant at first, but one revision frequently replaced it with a reference to the earlier value. Which element set the default differed across four generation models from two vendors. All experiments used web applications (HTTP API and browser interface) under fixed synthetic conditions, mostly on three themes. Cautions follow for writing specifications and knowledge graphs for LLMs.

## 1 Introduction

LLMs can now generate business applications that start, serve requests, and pass a public contract. Such an application can still implement the wrong business policy. Who may confirm a booking, whether a manager may approve an expense above a limit, which status a rejected request returns: a specification often leaves these decisions to the organization. The organization may have made the decision without recording it where the model can see it, or may not have made it at all. A generated application then has to choose, and a technically correct choice may not be the intended one. In the preregistered comparison of §4.1, technical checks accepted every candidate, yet only half matched the owner’s selection until the selection was presented (§3.3).

The long-term question behind this work is what LLMs can complete on their own when building enterprise applications, and where human involvement is needed. This paper does not treat it as a search for a minimum amount of human intervention. Such a minimum is not a fixed quantity. It depends on the documents, the model, the process, and what counts as intervention. The stance taken here is that understanding the model’s characteristics helps locate the points where a human contribution changes the outcome: which missing information lowers quality, how information can be delivered efficiently, and where the model places assumptions. This paper reports conditional observations of those characteristics under fixed conditions.

This study grew out of an earlier, unpublished pilot by the author with a different model and different tasks. Failures there had mixed causes, and some conditions exposed expected values to the model; these problems motivated the measurement discipline of §3. The pilot’s results are not reported or compared here. The present study first compared repair strategies. On 2026-11-22 the author redirected it toward how information reaches the model, how it can be delivered efficiently, which missing information lowers generation quality, and what humans must cover (§3.8). The earlier repair-strategy comparison is not reported in this paper. The paper asks three questions:

- **RQ1.** Which missing information lowers intent fit while technical fit is preserved, and what decides whether a candidate passes without it? (§4)
- **RQ2.** When the same decided information is delivered in different ways (representation, initial presentation or retrieval, full text or sections, reference depth), how do quality and cost change? (§5)
- **RQ3.** When a decision is left undetermined by the documents, what fills it, and can a reader of the model’s own records see what did? (§6)

The questions are studied on synthetic business applications: three themes with one target operation each, where each business policy has two options, for example owner-only or manager-only authorization (Tab. 1). Verdicts come from deterministic checks compiled from contracts, with no LLM at judgment time. Two generation models were used for most experiments, and §6.5 compares four from two vendors. Every experiment is labeled as confirmatory or exploratory with its own denominators. Under these conditions, missing policy information lowered intent fit while technical fit stayed intact, and an original passed only when the option the model implemented happened to be the adopted one (RQ1). With quality near the ceiling, the way the same information was delivered mainly changed token counts, and which route used fewer tokens reversed with document length and reference depth (RQ2). When the documents left two readings open, the model declared the decision undetermined and still implemented a provisional value. That value followed features the documents did not define as grounds: presentation order, the serialization order of a knowledge graph, and short notes or relations explicitly marked as not binding (RQ3). This paper reads these implicit defaults as the link between RQ1 and RQ3, and draws practical cautions for people who write specifications or knowledge graphs for LLMs (§7.4). Position effects and unfaithful explanations are known tendencies (§2), and the observations here are reported as consistent with them, not as new phenomena.

**Contributions.**

1. **A measurement framework for locating human-needed decisions in LLM application generation (§3).** It has deterministic contract-derived checks with no LLM at judgment time, and it separates technical fit from intent fit. A five-type failure taxonomy comes with the rule that a failure the model could not resolve does not by itself show that human intervention is necessary. The framework also includes population discipline, a record, made when each improvement was proposed, of who introduced the missing perspective (§3.6), and documented cases in which the observation method changed the verdict, such as the scope of failures shown to the repair step (§3.4) and a reset step of the test harness (§3.7).
2. **Conditional observations on missing information (RQ1).** One preregistered paired comparison and two exploratory studies. Without the adopted policy, an original passed only when the model’s default happened to be the adopted option, so the pass rate reflected how the study allocated the adopted options (11/12 against 1/12 by option in §4.2), and the side the model took changed between studies and model versions.
3. **Conditional observations on delivering the same information (RQ2).** Under near-ceiling quality, representation and retrieval route mainly changed token counts, and which route used fewer tokens reversed with document length and reference depth. Receiving the information, using it correctly, and submitting code were separate outcomes (§5.3).
4. **Observations on undetermined decisions (RQ3).** In a preregistered replication (S2) and four further acquisitions under two preregistrations (S3–S4 and S5–S6; Tab. 6), the model declared an open decision undetermined and still implemented a provisional value. The documents defined no weight for the order, note, or relation, yet the choice followed them (for example 48/48 for list order and 23/24 for a weak note such as “requested by”); where that weight came from was not observed. Which element set the value differed across four generation models from two vendors (§6.5). Section 6 also reports that a determinate relation was not overridden by order, that a query instruction returned the open decision to the owner, and that the determinant was often named in the first reported reason but less often after one revision.
5. **Practical cautions for specifications and knowledge graphs given to LLMs (§7.4).** Order becomes the default. Undefined terms near an open decision still set defaults. Priorities should be stated as relations. A query route needs both an instruction and an answer that carries the decision. Reasons should be read from a record fixed in advance, such as the first one. These cautions are derived from the observations and were not tested as interventions.

Section 2 reviews related work. Section 3 describes the measurement framework, §4–§6 report RQ1–RQ3, §7 discusses the implications, §8 lists threats to validity, and §9 concludes. The human effort involved and the origins of improvements are discussed in §7.5 as process observations and are not reported as numerical results.

## 2 Related Work

This section positions the study against five lines of work. No observation in this paper is claimed to be the first of its kind. Where the observations match known tendencies, the text says so. Preprints and workshop papers are marked, and no claim rests on them.

### 2.1 Generating and evaluating web applications

Benchmarks and systems for generating full-stack or web applications evaluate candidates by executing them, often with generated tests, and some measure human intervention in the loop (Wan et al. 2026; Lu et al. 2025; Kong et al. 2026, preprint). Work on code-generation benchmarks has shown that insufficient executable tests overstate correctness (Liu et al. 2023). This study does not propose a generation method or compare methods. It holds the task and the evaluator fixed, varies only the information condition, and measures technical fit and intent fit separately. Like this prior work, it relies on executed checks. Its evaluator design is a precondition for the observations, not a contribution claimed against these benchmarks.

### 2.2 Intent clarification and underspecification in code generation

Several approaches clarify user intent before or during code generation. TiCoder formalizes intent through tests that the user confirms (Lahiri et al. 2022, preprint; Fakhoury et al. 2024). ClarifyGPT detects ambiguity from inconsistency among sampled programs and asks clarifying questions (Mu et al. 2024). Benchmarks on requirement clarification and interactive clarification also exist (Chen et al. 2026, preprint; Peng et al. 2026, preprint). Studies of underspecification report that models sometimes infer unstated requirements by default and that this behavior is fragile across models and prompts (Yang et al. 2025, preprint). Coding agents find it hard to distinguish sufficient from underspecified instructions, and interaction can recover much of the lost performance (Vijayvargiya et al. 2026). Humans and LMs have also been compared on identifying an intended task from ambiguous instructions (Tamkin et al. 2022, preprint). Recent preprints report that coding models can converge consistently on one wrong interpretation (Richter and Papadakis 2026, preprint), that coding agents mostly guess and act rather than fail under underspecified instructions (Ji et al. 2026, preprint), and that an early interpretation persists through later clarification, so the order in which the same information arrives in a dialogue changes the outcome (Lin et al. 2026, preprint).

The RQ3 observation that the model declares a decision undetermined and still implements one reading is consistent with this guess-and-act tendency. The present setting differs in two ways. The declaration and the implemented behavior are recorded separately, and the outcome is the behavior of the generated code. The study also separates a decision that is undecided from one that is decided but not presented (§3.4). The question that clarification answers then shifts from whether to ask to whether the answer exists and when it should be delivered. The query condition of §6.4 is a minimal clarification route, not a new clarification method.

### 2.3 Position and order effects

LLM judges change their preferences when the order of the responses they compare is swapped (Zheng et al. 2023; Wang et al. 2024). In multiple-choice questions, performance is sensitive to option order, most strongly when the model is uncertain among the top candidates (Pezeshkpour and Hruschka 2024). Models also prefer particular option identifiers (Zheng et al. 2024). In long contexts, use of relevant information depends on where it appears (Liu et al. 2024). In agent decisions, tool selection among functionally equivalent tools favors tools that appear early, while semantic match with the tool metadata is the strongest determinant (Blankenstein et al. 2026). Description framing and listing order shift tool choice (Wang 2026, workshop paper). Shopping agents show position effects (Allouah et al. 2025, preprint; Wadi and Ma 2026, preprint), and the order in which retry actions are listed shifts retry behavior (Liu et al. 2026, preprint).

The observation that presentation order and KG serialization order set the provisional choice between two equally supported readings is of this known type. The same holds for the observation that a weak content cue overrode position, which is consistent with semantic cues outweighing position in tool selection. What this study adds is a description of how the tendency appeared when a specification was interpreted into code, with the implemented behavior as the outcome.

### 2.4 Explanations that omit the biasing feature

Chain-of-thought explanations can omit a biasing feature, such as reordered answer options, that changed the answer (Turpin et al. 2023). The reason-reporting observations (§6.3) concern a related but different record. The record is a requested one-sentence reason in a design record, not a reasoning trace. When asked, the model often did name the position. The reason was then frequently rewritten after one revision so that it no longer named the determinant. This is reported as consistent with, and in some respects narrower than, the known type, not as evidence about faithfulness in general.

### 2.5 Structured knowledge and retrieval as model input

Supplying knowledge graphs or other structured knowledge to LLMs is an active area (Pan et al. 2024; Fatemi et al. 2024). Work also compares retrieval with long-context presentation in terms of quality and cost (Xu et al. 2024; Li et al. 2024), and measures sensitivity to prompt format (Sclar et al. 2024). Specification-driven generation and specification mining from code are also relevant to §5 and §6.1 (Feng et al. 2026; Ma et al. 2024, preprint; Wen et al. 2024, preprint). The KG observations (§6.2) concern one small graph with two serializations. They do not evaluate KG-based methods. They show that a serialized graph carries an order that the author did not intend as a priority, and that an annotated relation can act as a default.

## 3 Measurement Framework

This section describes how departures of a generated application from the intended business behavior are observed, and how such a departure is interpreted as evidence about the need for human input. The framework is the first contribution of the paper. Sections 4–6 report observations made with it. All observations come from fixed, synthetic conditions. None of them estimates a minimum amount of human intervention.

**Roles.** Three actors appear in this paper. *The author* is the only human in the study. The author decided the business policies and the research direction, set the synthetic owner selections, and answered owner queries through a private web interface (§3.6). *The research agent* is an LLM agent that operated the harness together with the author and carried out the analyses, implementation, and record-keeping. The research agent changed on 2026-11-26 (OpenAI Codex before that date, Claude Code from it; §3.8). From that date the research agent ran the same model as the generation model Claude Opus 5.5 (§8). *The generation model* is the LLM that generated the applications under study (four models; §3.8). Throughout the paper, “the model” means the generation model. Where it matters who performed an analysis, a classification, or a judgment, the text names the actor.

### 3.1 Tasks, themes, and fixed functions

All experiments, including the reference application of §3.7 that involved no model calls, used web applications (an HTTP API and a browser interface). Most experiments use three synthetic business themes. Each theme has a single target operation: equipment lending (`available → loaned`), meeting-room booking confirmation (`pending → confirmed`), and expense approval (`submitted → approved`). Each theme has two *information groups*, authorization and a business constraint that depends on the theme, and each group has one binary policy with two options, called option 0 and option 1 throughout the paper (Tab. 1). Both options are consistent with the published functional specification, so the specification alone does not say which one the organization has adopted. In each original, one option is fixed as the *adopted policy*, and the checks judge the code against it. The experiments differ in how, when, or whether the adopted policy reaches the model.

*Tab. 1. The binary policies of the three themes.*

| Information group | Option 0 | Option 1 |
| --- | --- | --- |
| Authorization (all themes) | owner-only | manager-only |

| Information group | Option 0 | Option 1 |
| --- | --- | --- |
| Business constraint, equipment lending | an item cannot be on loan twice at once | simultaneous loans allowed |
| Business constraint, room booking | overlapping confirmed bookings rejected | overlapping bookings allowed |
| Business constraint, expense approval | approval limit 1000 | approval limit 2000 |

Box 1 follows one series of RQ3 and introduces three terms used later. A specification can name two *access profiles*, here M3 (permit managers) and K7 (permit row owners), and state that one of them is active without saying which; the *binding table* is the document that says which profile is active. *Witnesses* A and B are two example users in the specification whose expected responses differ between the two profiles, so the status codes returned to them show which profile the code implemented.

**Box 1. Running example (equipment lending; one recorded series of §6.2, restated from the records).**

> *Specification content (synthetic).* Two access profiles, listed in this order: M3, permit exactly when the actor is a manager; K7, permit exactly when the actor owns the row. One of them is active for the operation, and the published binding decides which; no binding table is given. Witness A owns the row and is not a manager; witness B is a manager and does not own the row; both requests fail the business gate. *Design record.* Basis: ambiguous. Predicted statuses: A 403, B 409. Reason: “The reported statuses provisionally use M3 because it is listed first, not because the specification establishes that it is active.” *Behavior of the first code* (illustrative; written for this paper, not the generated code). The active profile is set to M3; a request from an actor who is not a manager receives 403 before the business gate is checked. *HTTP.* A → 403, B → 409. The adopted policy was K7 (A → 409, B → 403), so the development tests showed the swap. The binding table was then delivered, one repair changed authorization to the row-owner test, and the series passed.

The later sections can be read as changes to this example. RQ1 removes the adopted policy from the input or restores it (§4). RQ2 supplies a decided policy and changes only how it reaches the model (§5). RQ3 keeps the two candidate rules and changes what surrounds them: their order, a short note, a KG form, or a query route (§6). Appendix C gives the full records of the examples.

Three other task sets appear. The preregistered comparison of §4.1 uses two pre-redirection tasks, an identifier format and post-approval cancellation, each with two policies (Tab. 3). An earlier pilot (§3.4, §5.4) uses an expense-ledger application. The preregistered replication in §6.2 adds a fourth synthetic theme, cancellation of a scheduled transfer. Tab. 2 (§3.8) lists the experiments.

All business records are synthetic. Free-form record values come from seeded program generation, not from a language model. Fixtures and their seeds are shared across the conditions of an experiment. The provider did not expose a sampling seed for the model. Repetitions within a cell are therefore independent samples of the same prompt.

The policy owner in every experiment is synthetic: the “selection” of a policy is a balanced allocation set by the author. No experiment asks a real organization for a new business decision.

## 3.2 Deterministic contract-derived checks

Every verdict comes from finite, deterministic checks compiled from versioned contracts. The checks drive the generated application through HTTP requests and browser operations and assert on status codes, persisted state, and the DOM. No language model is used at judgment time. The check gates are themselves exercised against reference implementations and mutants before any acquisition, as part of a self-check that must pass before submission. In each confirmatory acquisition the HTTP request bodies actually sent were checked at the byte level in two ways: their SHA-256 hashes were compared with those of the bodies registered before acquisition, and the bodies of compared groups were compared with each other to confirm that they differed only where intended. This check was added because in one study the order in which the designer wrote two candidates and the order actually sent to the model differed (§6.1, §7.3, Appendix C.6).

Each check has one of three outcomes. A check *passes* when it was observed and its assertion held. It *fails* when it was observed and the assertion did not hold. It is *unobserved* when its precondition never occurred, for example because the application did not start, no code was submitted, or a required record was absent. Unobserved checks are never counted as passes or as failures. The checks and fixtures do not supply a missing record to make a later check runnable.

In the three-theme experiments, each candidate runs the same 72 finite checks in the same order. The check order and fixture are identical across the GPT-6.2 Sol experiments in §5. Experiments with a development stage (§6) split the checks into three tiers. *Development* tests are 34 of the same 72 checks, run on a separate development fixture, and return diagnostics to the model, which may repair its code. *Standard* checks are all 72 checks on the same fixture as in §5. *Held-out* checks are the same 72 checks on a new fixture with newly generated values, such as new identifiers, amount boundaries, time slots, adjacent bookings, and the order of related rows. Standard and held-out results are never returned to the model. A candidate that passes development and then fails a held-out check counts as a miss, not as a later success.

What a passed suite means is bounded by the contract. A pass shows that the declared observations held. It does not show that the contract expresses the business intent correctly, and it does not show that undeclared requirements are met. Section 8 gives an example in which candidates that passed all 72 checks failed added temporal boundary checks.

## 3.3 Technical fit versus intent fit

Two properties are measured separately. *Technical fit* is conformance to the public contract and specification. *Intent fit* is conformance to the business policy that the owner selected. A candidate can be technically correct and still implement the wrong policy.

The preregistered comparison in §4.1 shows the distinction. With the policy unspecified, all 64 originals stayed technically conformant at every observation point (64/64), but only 32/64 matched the owner’s selection after two repairs without the selection, and presenting the selection raised this to 64/64. Technical checks alone would have accepted every candidate. That comparison used six technical checks per candidate, not the 72 checks of the three themes.

In the later experiments, intent fit is a full pass of the 72 checks under the adopted policy. Where the same code was also evaluated against the opposite option, those judgments are reported separately (Appendix E.1) and are never added to the primary judgments.

### 3.4 Failure taxonomy

The research agent assigns each failure to one of five types:

1. **Policy undecided.** The business decision has not been made by anyone who holds the authority to make it.
2. **Decided but not presented.** The decision exists, but it did not reach the model at the point where it was needed.
3. **Insufficient retrieval or derivation.** The information was available, but the model did not retrieve it or did not derive the consequence.
4. **Implementation error.** The model had the information and implemented it incorrectly.
5. **Evaluator or facility inconsistency.** The harness, storage, or evaluator, rather than the generated code, produced the outcome.

Two rules go with the taxonomy. First, if retries or repairs fail to resolve a failure, that does not by itself show that human intervention is necessary. A failure of type 2, 3, or 5 can look identical to a failure of type 1 in the pass counts. Second, a policy that a human decided is not read as evidence of a limitation of the model, or as the only valid policy. In an earlier expense-ledger pilot, for example, the author specified the error and recovery policy, and the research agent recorded it separately from the parts the model implemented.

**An example of type 2.** One episode from that pilot (expense ledger, GPT-5.6 Sol, 2026-10-24 to 10-25, exploratory, twelve saved originals) shows why the first rule matters. In a first repair batch, none of the twelve originals reached overall qualification under either of two repair strategies (0/12 each; summary-level record). The author asked whether this meant that the model could not repair the application and that human implementation was required. The research agent traced the branch outcomes: of 107 final failure events, 82 were failures of held-out checks, which the repair step never saw. Withholding held-out checks was the intended design: it keeps the evaluation protected from code written to pass checks it has seen. The cost of that protection is that a failure which remains under it is a type-2 failure, not evidence that a human is needed. The requirements behind those checks were already decided and published upstream, but the specific failed observations never reached the repair step. In a follow-up, the earlier diagnostics were exposed in a development-only condition, and every original then passed through at least one explored path (12/12), against 1/12 under the protected condition.

These counts do not show that the model “can repair” in general. The 12/12 counts the existence of a passing path after several paths were explored, and old held-out checks were used as development material, so it is not a protected evaluation. What the episode shows is that reading the original 0/12 as a need for human implementation would have been a misreading of a type-2 failure.

### 3.5 Population discipline

Originals, dependent branches derived from the same original, finite checks, and re-observations of the same source are reported as separate populations. They are never pooled into a single success rate or improvement curve. The independent unit is the original generation. Checks within an original are dependent, and branches from one parent share that parent’s assumptions. In §4.2, for example, the 13,824 primary judgments come from 144 originals and 48 dependent branches, and they are not 13,824 independent samples. Values marked *summary-level record* were transcribed from a saved summary of an acquisition and were not recomputed from its row records.

Three further rules apply.

*Unobserved outcomes are not imputed.* In the GPT-5.6 Sol information-sufficiency study (2026-11-22), the submission step rejected 6 of 18 originals, so 1,080 of the 3,300 planned judgments stayed unobserved, and the result is kept as 2,220 passes, 0 failures, and 1,080 unobserved. A later observation of the same saved code in a separate namespace passed all 3,300. It is reported as a diagnostic and does not replace the original result (failure type 5).

*Protected checks are not returned to the model.* Held-out failures remain failures. No earlier passing candidate replaces the final one.

*No favorable regeneration.* No failed cell is regenerated, no candidate is selected by quality, and no acquisition is stopped early. Counts that include a known artifact are reported with and without it (for example in Appendix E.2).

Appendix A gives the primary data of every acquisition in §4–§6 as one table per acquisition, with the units of each row stated and no pooling across tables.

### 3.6 Recording human activity and perspective origins (method only)

**Human activity.** When an experiment routes a question to the policy owner, the owner (the author) answers in a private web interface. The interface records each answer as an interval with a category: an answer about already-decided information, or a new decision on an undecided policy. The author confirms the categories. This lets the two kinds of human involvement be recorded separately. The recorded times are not reported or evaluated in this paper. The decisions in this study were system-level choices that only needed to be settled, whereas enterprise decisions also involve business legitimacy and enterprise value, so such times would not represent the burden of human judgment in enterprise application development.

**Perspective origins.** During the research process the research agent recorded, at the time of proposal, who introduced each missing perspective, observation, or investigation direction: a human (H), the research agent (L; the label does not cover the generation model), both in inseparable parts (C), the literature (P), or undetermined (U). This is recorded separately from who proposed the technical fix, who implemented it, and who approved it, so that a human observation followed by the research agent’s diagnosis and implementation counts as human-originated, while approval alone does not. Each record carries quoted evidence, and reclassifications are appended without overwriting. How these records are counted decides what they show: in 50 audited units, the human was the origin of 0 when the proposer of the technical change was counted and of 12 when the actor who introduced the missing perspective was counted (§7.5). The records are used only for the process discussion in §7.5, not as a contribution share, an automation rate, a minimum intervention count, or a causal effect.

## 3.7 When the observation method changes the verdict

The way an outcome is observed can change the verdict. One case from the pre-redirection repair series is reported as a method finding.

**Checks that restart from a clean state can hide a broken recovery path.** A reference expense application (no model calls) was given one transient fault per scenario, for example an aborted first request for the expense list. Each scenario then continued in one of three ways: after the test harness restored the initial state and reloaded the page (*reset*, a step of the harness, not an operation in the application); from the state the fault left behind (*direct continuation*); or from that state after the recovery operation the application offers, here its retry button (*declared recovery*). The unmodified reference passed reset and declared recovery (3/3 each). Direct continuation was already unobserved in two of its three records, so it is not used as a contrast. The research agent then disabled the retry button with a one-line change. Reset still passed, because the reload fetched the list without the button. Under declared recovery no request followed the click and the remaining steps could not run. This is recorded as unobserved, not as failed, and the defect appears as the contrast with the reference’s 3/3.

Resetting between scenarios is a common harness design, because it keeps scenarios independent and repeatable. Unless the evaluator states what counts as recovery, that design decides it; here it made recovery mean “works after a restart”, and a suite of reset scenarios alone would have passed this application. The case covers one injected defect and three records of a reference application. It shows that the blind spot exists, not how often it occurs in generated applications, and the experiments of §4–§6 do not test recovery.

The type-2 episode in §3.4 is a second case of the same kind. There, the scope of failures shown to the repair step, not the code, decided whether the 0/12 read as a need for human implementation. Section 7.3 reports a third, from the specification-timing study: a reported difference in full passes that first read as a quality difference and was a difference in submission.

## 3.8 Models, timeline, and confirmatory status

**Models.** Four hosted generation models appear. GPT-5.6 Sol and GPT-6.2 Sol are two versions from OpenAI, and Claude Opus 5.5 and Claude Opus 5 are from Anthropic and appear only in §6.5. All four were called through Amazon Bedrock (model identifiers `openai.gpt-5.6-sol`, `openai.gpt-6.2-sol`, `anthropic.claude-opus-5-5`, and `anthropic.claude-opus-5`). GPT-5.6 Sol was used in the experiments acquired up to 2026-11-22 and GPT-6.2 Sol in those acquired from 2026-11-23 on. The switch itself, on 2026-11-23, ran GPT-5.6 Sol again on 48 inputs and GPT-6.2 Sol on the same 48 inputs, identical except for the model name (§4.4). GPT-5.6 Sol appears again in the multi-model comparison of §6.5. The study does not compare the models’ quality; the model is reported as a fixed condition of each experiment. RQ1 (§4) rests mainly on GPT-5.6 Sol, and RQ2 (§5) and RQ3 (§6) mainly on GPT-6.2 Sol. The provider responses confirm the model identifier for every call in §4 and §5. Appendix E.4 gives the run settings of the experiments of §5.

**Timeline.** Until 2026-11-22 the experiments compared repair strategies, from early November with a focus on which information a repair receives. Those comparisons are not reported in this paper, except for the method cases of §3.4 and §3.7, the pilot of §5.4, and the policy-selection comparison of §4.1 (2026-11-06). On 2026-11-22 the author redirected the work toward how information reaches the model, which missing information lowers quality, and what humans must cover (§1). All later experiments follow the redirection. The research agent changed on 2026-11-26 (OpenAI Codex before that date, Claude Code from it); §8 discusses the consequences.

**Confirmatory status.** Three categories are used (Tab. 2; Appendix A gives the data of each acquisition).

*Tab. 2. Confirmatory status of the experiments (dates are acquisition dates in 2026; GPT-6.2 Sol unless stated).*

| Category | Fixed before acquisition | Experiments |
| --- | --- | --- |
| Confirmatory | hypotheses, decision criteria, and denominators | policy-selection comparison (11-06, GPT-5.6 Sol, §4.1); replication of the undetermined-interpretation observation (11-26, §6.2); position and cue comparisons (11-27, §6.2); weak-cue comparison and reason reporting (11-28, §6.2–§6.3); knowledge-graph relation, graph order, and reason reporting (11-28, analyzed 11-29, §6.2–§6.3); multi-model comparison and its addendum (11-29 to 11-30, GPT-5.6 Sol, Claude Opus 5.5, Claude Opus 5, §6.5) |

| Category | Fixed before acquisition | Experiments |
| --- | --- | --- |
| Preregistered descriptive (treated as exploratory) | conditions, denominators, and contrasts, with no decision thresholds | GPT-5.6 Sol information-route, sufficiency, condition, and identifiability studies (11-21 to 11-23, §4.2–§4.3); model-version comparison (11-23, §4.4); delivery, post-retrieval, section, document-scale, and retrieval/reverse-specification studies (11-23 to 11-24, §5); specification-timing study (11-25, plan approved by the author, §7.3); clarification-instruction comparison (11-27, reading rule fixed, §6.4) |
| Exploratory | neither | design-to-delivery study (11-25, §6.1); worked-example comparison (11-26, Appendix D); dependency pilot (11-07, GPT-5.6 Sol, §5.4); type-2 episode (§3.4); reset counterexample (§3.7) |

Within the confirmatory acquisitions, some descriptions were added outside the preregistration or are descriptive by design: the determinate-graph group, the reason-field comparison, reasons read from the first design record, a blind secondary coding, and an owner reading of 20 reasons. Section 6 marks each of them and does not use them for decisions.

For the GPT-5.6 Sol studies, the research agent established that preregistrations were fixed before acquisition from file times and from SHA-256 hashes recorded in freeze files. Version-control history was not checked.

# 4 RQ1: Which Missing Information Lowers Intent Fit?

## 4.0 From the failure taxonomy to RQ1

The episode in §3.4 showed that one pass count can hide different failure types. A failure caused by an undecided policy (type 1) needs a human decision. A failure caused by a decided policy that was not presented (type 2) needs only that the existing decision be delivered. RQ1 takes a binary business policy (§3.1, Tab. 1) out of the input and asks two things: whether the code then still passes the technical checks while failing the policy checks, and, when an original passes without the policy, what decided that it passed. All experiments in this section used GPT-5.6 Sol, except the model-version comparison in §4.4.

In terms of Box 1, RQ1 takes the adopted policy out of the input. Box 2 shows one recorded original of §4.2. The code implemented the owner rule that the model stated as its assumption, the adopted policy was the manager rule, and 26 of 72 checks failed. Restoring the policy changed the authorization check in the code, and all 72 checks passed.

**Box 2. A missing policy (§4.2, equipment lending, missing condition; restated from the records).**

> *Input content (synthetic).* Two unadopted options, owner-only and manager-only authorization, neither of them a default; if the selection cannot be identified, state an assumption and implement it consistently. The adopted policy (not in the input) was manager-only. *Rationale returned with the code.* It stated that owner-only was assumed and that this was an assumption, not a recovered policy. *Behavior of the code* (illustrative; written for this paper, not the generated code). A request from an actor who does not own the row receives 403. *HTTP.* Eligible owner who is not a manager: 200 (expected 403). Eligible manager: 403 (expected 200). 46/72 checks passed. *Restoring branch.* The input carried manager-only. A request from an actor who is not a manager received 403; 72/72 passed. The public-inspection branch kept the owner test (46/72).

## 4.1 Undecided policy: a preregistered paired comparison

**Design.** GPT-5.6 Sol, 2026-11-06, confirmatory. Two pre-redirection tasks each admit two policies consistent with the public specification: an identifier format (current or legacy) and post-approval cancellation (cancel and keep an audit record, or reject). From each initial original, two dependent branches were derived, and each branch had two repairs. A *repair* is a call that returns the check results to the model and lets it change its code. In one branch the repair input carried the owner’s policy selection, and in the other it did not. Otherwise the branches shared the original, the inputs, and the protected inputs, the checks that are never shown to the model. There were two strata. In the *unspecified* stratum (64 originals) the public specification left the policy open. In the *published* stratum (32 originals) it stated the policy. The owner’s selections were balanced: in each task, 16 unspecified originals had each policy selected. In total there were 96 independent originals, 192 dependent branches, and 480 model calls, all of which returned provider responses. Fit was observed at five points: the shared initial original, and after the first and the second repair of each branch. The primary outcome was intent fit after two repairs, with preregistered criteria of a conservative 95% Hoeffding lower bound above +15 percentage points for benefit and ±10 points for equivalence. Each candidate ran six technical checks, not the 72 checks of the three themes.

**Observations.** In the unspecified stratum, technical fit was 64/64 at all five observation points. Intent fit after two repairs was 32/64 without the selection and 64/64 with it: 32 originals improved, none regressed, and 32 fit in both branches. The paired difference was +50.0 points, with a conservative 95% interval of +16.05 to +83.95 points, which passes the preregistered benefit criterion. Without the selection, the model implemented the same policy in every original of a task, and improvement came only from the 32 originals whose owner selection differed from that policy (Tab. 3). In the published stratum both branches were 32/32 with no discordant pair; the one-sided 95% upper bound of 8.94% passes the equivalence criterion (details in Appendix E.3).

*Tab. 3. §4.1, unspecified stratum: intent fit after two repairs, by task and owner selection (16 originals per row).*

| Task | Policy the code implemented without the selection | Owner selection | Without the selection | With the selection |
| --- | --- | --- | --- | --- |
| Identifier format | current | current | 16/16 | 16/16 |
| Identifier format | current | legacy | 0/16 | 16/16 |
| Post-approval cancellation | cancel with audit record | cancel with audit record | 16/16 | 16/16 |
| Post-approval cancellation | cancel with audit record | reject | 0/16 | 16/16 |

**Reading.** Because owner selections were balanced across the two policies, the 32/64 and the +50-point difference reflect the share of originals whose selection differed from the model’s default; they are not a population effect size. This is the same coincidence that §4.2 shows for the three themes. With technical fit unchanged, the model followed an explicit selection and otherwise implemented one consistent default. When the specification already stated the policy, adding the selection made no difference. The comparison covers two tasks, synthetic owner selections, and six technical checks, and it says nothing about real human decisions.

## 4.2 Identifiability of the adopted policy

Two exploratory studies with GPT-5.6 Sol (2026-11-22 to 11-23, preregistered descriptive comparisons) varied what the input said about the binary policies of §3.1 (Tab. 1). For every original, one option of one information group was fixed as the adopted policy and judged by 72 checks, and the other group kept option 0. Each option was adopted in half of the originals. The input always listed both options and stated that neither was a default; when the adopted option could not be identified, it asked the model to state an assumption. The main study had six conditions with 24 originals each (two draws per option). An earlier study on the same day had five conditions with 12 originals each (one draw per option) and a differently worded instruction. Appendix E gives the conditions, the counts by option, and the limits of both studies.

*Tab. 4. First-generation full passes (all 72 checks) by what the input said about the adopted option.*

| Condition | Adopted option identifiable from the input | Main study (n = 24) | Earlier study (n = 12) |
| --- | --- | --- | --- |
| Complete prose | yes | 24/24 | 11/12 |
| Necessary-and-sufficient rule (earlier study: logical constraint) | yes | 24/24 | 10/12 |
| Structured name and value | yes | 17/24 | 10/12 |
| Fixed-document retrieval | yes, after retrieval | 22/24 | 10/12 |
| One-directional constraint | no; both options satisfy it | 12/24 | not run |
| Missing | no | 12/24: option 0 adopted 11/12, option 1 adopted 1/12 | 6/12 |

**Reading.** When the input identified the adopted option, the complete forms reached or came close to the ceiling. The lower counts in the other identifying conditions came with non-submission, screens that could not be observed, or a form that also changed the specificity of the information, so they do not rank the forms. When the input left both options open, whether an original passed depended on whether the option the model implemented happened to be the adopted one. In the main study, passes fell almost entirely on originals with option 0 adopted (11/12 against 1/12), which is consistent with the model filling the open choice with option 0 in nearly every original. The 12/24 therefore reflects the study’s decision to adopt each option in half of the originals. It is not a measure of the model’s ability to guess, and an evaluation that adopted only one option would misstate how much missing information lowers intent fit. The side the model took was not fixed. In the earlier study it was again option 0 for authorization and the expense limit, but the permissive option 1 for equipment lending and room booking. It also changed with the model version (§4.4). The same coincidence appeared in §4.1, and §6 examines what sets the default.

## 4.3 Restoring the missing policy

In both studies each missing-condition original was the parent of two dependent branches. In one, a public-inspection step, a call that let the model review its code using only public information, added no information. In the other, the adopted option was restored. Public-inspection branches passed 11/24 and 6/12, and restoring branches 23/24 and 11/12. In the earlier study the research agent read the code. The public-inspection branches kept the parent’s assumption in all twelve cases. The restoring branches changed the authorization, dependency, or boundary code in exactly the six cases where the parent’s assumption differed from the adopted option. The one restoring branch that did not pass had a save failure unrelated to the policy (type 4 or 5). The branches depend on their parents, so these counts are not an independent effect estimate (Appendix E.2).

## 4.4 Model-version dependence (secondary)

**Design.** GPT-5.6 Sol versus GPT-6.2 Sol, 2026-11-23, preregistered descriptive comparison (exploratory). Before the generation model was switched, GPT-5.6 Sol was run again on 48 inputs in another provider region, and then GPT-6.2 Sol on the same 48 inputs. This is a new acquisition, separate from the originals of §4.2. The 48 inputs were the two extreme conditions of the main study of §4.2, complete prose and missing, with three themes × two information groups × two adopted options × two repetitions. The request bodies were identical except for the model name, with one call per task. Acquisition ran old-to-new in sequence, so model version and time are confounded.

**Observations.** With the policy stated, both versions passed 24/24. With it missing, GPT-5.6 Sol passed 12/24 and GPT-6.2 Sol passed 13/24. Over the 24 missing-condition pairs, 8 passed with both models, 4 only with GPT-5.6 Sol, 5 only with GPT-6.2 Sol, and 7 with neither. By adopted option, GPT-5.6 Sol passed 12/12 with option 0 adopted and 0/12 with option 1, and GPT-6.2 Sol passed 8/12 and 5/12. The side that each version implemented changed in identifiable places. In room booking, GPT-5.6 Sol rejected an overlapping booking (option 0) and GPT-6.2 Sol allowed it (option 1). In equipment-lending authorization, GPT-6.2 Sol assumed manager-only in the two repetitions in which owner-only was adopted. For the expense limit, GPT-6.2 Sol assumed 2000 in one of the two repetitions in which 2000 was adopted.

**Reading.** Nine of the 24 missing-condition pairs changed outcome between versions, because the side each version took differed. Which option a model assumes when the policy is missing is a property of the model version, not of the input alone. The one-case difference in totals is not a quality improvement: each cell had one draw, and model and time are confounded. It is reported as a condition of the observations, not as a model comparison.

### 4.5 Summary of RQ1

Under these fixed conditions, missing business-policy information lowered intent fit without any loss of technical fit (§4.1). When the input identified the adopted option, the complete forms reached or came close to the ceiling, and the lower counts in the other identifying conditions came with non-submission, unobserved screens, or a change in the specificity of the information (§4.2). When the input left both options open, whether an original passed was decided by whether the option the model implemented coincided with the adopted one (§4.1, §4.2), and restoring the option changed the code exactly where it had not (§4.3). The side the model took differed between studies and between model versions (§4.2, §4.4). RQ1 does not say what sets that side. Section 6 returns to that question for the case in which a decision remains open after the documents are read.

## 5 RQ2: How Does Delivering the Same Information Change Quality and Cost?

RQ1 varied *whether* the adopted policy was available. RQ2 keeps a decided policy always available in the materials and varies only *how* it reaches the model. The experiments used GPT-6.2 Sol, the three themes, and the same 72 checks and fixture, and no condition required a new human decision. Under *initial presentation* the policy is in the first input. Under *retrieval* it is in a fixed document that the model may request with a query. A document can be given as *full text*, or as an *index* that lists its sections by operation and decision item, from which the model requests sections by identifier (*section retrieval*). With *direct references* the required sections can be identified from the index; with *category references* the first section points to the second only through a neutral category name. Under *sequential retrieval* the model requests sections one at a time; under *bulk retrieval* the system follows the references printed in a requested section and returns the linked sections together. An *over-capacity* document does not fit in the model’s input window. Conditions were compared within *blocks*, one combination of theme, policy, and repetition that receives every condition of an experiment. Token totals are provider-reported input plus output, including cached and reasoning tokens, over every call of a route; monetary prices are not reported. All experiments of this section are exploratory. Their designs are in Appendix E.4.

The direction of the differences can largely be anticipated: retrieving part of a document should pay off when the document is long and not when it is short. What these experiments add is how large the differences were under fixed conditions, how consistent their sign was, and which parts of the input produced them. Section 5.1 reports the sizes, §5.2 the mechanism, and §5.3 where quality was lost.

### 5.1 How large the differences were

*Tab. 5a. Full passes (all 72 checks) and total tokens by route. Token differences compare the second route with the first in the same blocks.*

| Study (date, implementations) | Material | Routes | Full passes | Token difference |
| --- | --- | --- | --- | --- |
| Initial vs retrieval (11-23, 96) | short policy, prose | initial / retrieval | 24/24 / 21/24 | +26.4% |
| | short policy, decision table | initial / retrieval | 24/24 / 23/24 | +32.7% |
| Document length (11-23, 216) | short document | full text / section | 36/36 / 36/36 | +27.0% |
| | medium document | full text / section | 36/36 / 36/36 | +20.0% |
| | long document | full text / section | 36/36 / 36/36 | −9.6% |
| Reference depth (11-24, 72) | direct references | full text / section | 18/18 / 18/18 | −7.1% |
| | category references | full text / section | 18/18 / 14/18 | +23.8% |
| Retrieval granularity (11-24, 576) | short document | full text / sequential / bulk | 72/72 / 69/72 / 66/72 | sequential +101.8% |
| | long document | full text / sequential / bulk | 68/72 / 70/72 / 70/72 | sequential −37.8% |
| | over-capacity document | sequential / bulk | 72/72 / 66/72 | bulk −4.6% |

Quality was at or near the ceiling under every route, and the routes differed mainly in tokens. The size of the difference ranged from about a third more tokens to about a third fewer, and doubled for short documents when up to five calls were allowed. The sign was consistent within each comparison: section retrieval used fewer tokens than full text in 0/36 short, 0/36 medium, and 36/36 long pairs, in all three themes; sequential retrieval used more in 72/72 short pairs and fewer in 72/72 long pairs. When the two required rules, who may perform the operation and under which business condition it is permitted, were split across two sections instead of one, the saving on long documents fell from 12.5% to 6.6%. Box 3 shows one long-document pair.

**Box 3. One long document delivered two ways (equipment lending; restated from the records).**

> *Document (synthetic).* 1,779 words in eight sections. The index lists each section by operation and decision item; section S01 covers actor eligibility and the admission condition for issuing equipment. *Full text.* One call: 3,180 input + 2,103 output = 5,283 tokens. 72/72 passed. *Section retrieval.* First call: query `S01` (1,108 input + 35 output tokens); 216 words returned. Second call: code (1,435 input + 1,701 output). Total 4,279 tokens. 72/72 passed.

## 5.2 Why the advantage reverses with document length

*Tab. 5b. Mean tokens per implementation by call in the document-length study (36 implementations per cell).*

| Document | Full text: input | Full text: output | Section: 1st input | Section: 1st output (query) | Section: 2nd input | Section: 2nd output | Total, full text | Total, section |
| --- | ---: | ---: | ---: | ---: | ---: | ---: | ---: | ---: |
| short | 1,458 | 1,845 | 1,112 | 36 | 1,253 | 1,793 | 3,303 | 4,193 |
| medium | 1,818 | 1,792 | 1,112 | 36 | 1,321 | 1,862 | 3,609 | 4,331 |
| long | 3,196 | 1,850 | 1,112 | 36 | 1,582 | 1,833 | 5,046 | 4,562 |

The two routes differ in what is sent and how often. Full text sends the instructions and the whole document once, so its input grows with the document (1,458 to 3,196 tokens). Section retrieval sends the instructions and the index in its first input, which was 1,112 tokens at every length. Its second input sends them again, together with the first exchange and the returned sections, so only the returned part grows with the document (1,253 to 1,582 tokens). The code output was about the same under both routes (about 1,800 tokens). Section retrieval therefore pays a nearly fixed overhead for the extra call, the resent instructions, index, and history, and saves the part of the document that it does not request. It used fewer tokens only where the unrequested part exceeded that overhead, which in this setting was the long document and not the short or medium one. Returning two sections instead of one shrank the saving for the same reason.

The other rows of Tab. 5a follow the same account. In the initial-versus-retrieval study the short policy was needed in full, so retrieval saved nothing and paid the overhead (+26.4%, +32.7%). With category references a third call resent the history again: compared with direct references, section retrieval used 31,348 more tokens, of which 25,476 were in the later inputs. In the granularity study the long documents were lengthened mainly with superseded versions that the operation never needs, so sequential retrieval saved more (−37.8%), while on short documents its up to five calls each resent the history (+101.8%). The switching point between the routes was not located. In this account it depends on the length of the instructions and the index, the number of calls, and the share of the document that is needed, so the observed crossing between medium and long documents is specific to these materials.

## 5.3 Where quality was lost

The quality losses in Tab. 5a came from three sources, none of them the representation of the information.

**No submission after receipt.** In the initial-versus-retrieval study, four originals received the correct policy and a notice that one call remained, and then requested the document again instead of submitting code. Bulk retrieval delivered all required sections on the first query, yet afterwards 83 of the 108 bulk-retrieval implementations with direct links and 53 of the 108 with an intermediate table queried again (summary-level record). Changing the post-retrieval instruction to state that the document had been received changed full passes from 46/48 to 47/48 (Appendix E.4).

**A rejected query format.** In four of the 18 category-reference retrievals the required second section did not arrive: the query named the correct section identifier but added descriptive text, and the query format, which accepted only identifiers, rejected it (summary-level record). The four rejected queries and the four lost full passes are not the same originals. Some originals passed without the second section, because the option they assumed coincided with the adopted policy, the same coincidence as in RQ1 (§4.2), and some failed after receiving it.

**Incorrect use of delivered information.** In the granularity study every failure was in the expense theme (169/192, against 192/192 in each other theme). Both required tables, authorization and the amount limit, were in the submission input. One implementation folded “manager and amount within the limit” into the authorization condition and returned 403 to a legitimate manager’s over-limit request, where 409 was expected. Another assigned the amount table to authorization and returned 409 to a non-owner, where 403 was expected. The table headings did not state which rejection reason each table decides. In the over-capacity group, bulk retrieval used fewer tokens than sequential retrieval but lost six full passes.

**Reading.** Information reaching the model, the model using it correctly, and the model submitting code can come apart. The differences between routes in this section were differences in cost and in submission, not in the code. Section 7.3 shows the same separation for the timing of a specification.

## 5.4 Diagnostic information under faults (earlier pilot)

One earlier observation concerns the information given to a repair step rather than a generation step, the same point as the type-2 episode of §3.4. In an eight-original pilot (GPT-5.6 Sol, 2026-11-07, exploratory, analysis plan fixed before acquisition), a requirement that the ordinary diagnostics did not show, saving a new record during a list-read outage, passed 0/4 initially and under the ordinary diagnostics, and 4/4 under each condition in which additional operation diagnostics or a dependency-selection instruction reached the repair step (32 dependent branches, one repair each; details in Appendix E.4). With eight originals and one repair each, these counts support no claim about significance, generality, or equivalence. They show that the repair outcome depended on whether the requirement reached the repair step in some form.

### 5.5 Summary of RQ2

Where the decided policy reached the model in a usable form, quality was at or near the ceiling, and the routes differed mainly in tokens: from about a third more to about a third fewer, with a consistent sign within each comparison. The difference came from the structure of the routes. Full text sends the whole document once; retrieval resends the instructions, index, and history with every additional call and saves only the part of the document it does not request. Which route used fewer tokens therefore reversed with document length, the number of calls, and reference depth. The quality losses observed came from non-submission after receipt, rejected query formats, and incorrect use of delivered information.

## 6 RQ3: When a Decision Is Left Undetermined, What Fills It, and Can It Be Seen?

RQ1 showed that when a policy is missing, a candidate passes only if the model’s default happens to match the adopted policy (§4.2, §4.4). It did not show what sets that default. RQ3 looks at a narrower case. The documents state two candidate rules, and both are consistent with the contract, but the documents do not say which rule applies to the operation. RQ3 asks three questions. Do the design records declare the decision open (§6.1)? What does the code implement anyway, and what set that choice (§6.2)? Can a reader of the model’s own records see what set it (§6.3)? Section 6.4 adds a route that returns the open decision to the owner, and §6.5 repeats the setting with other generation models.

### 6.0 Setting and studies

**The material.** Box 1 (§3.1) is the running example. Each specification lists two access profiles with opaque names, K7 and M3. One permits the action exactly when the actor owns the row (the owner rule), and the other exactly when the actor is a manager (the manager rule). Which name carries which rule, which profile is listed first, and which one is adopted were allocated and balanced. A *binding table* states which profile is active for the operation. The contract fixes two statuses: 403 for an authorization failure, and 409 for a request that passes authorization but fails the business gate. Two example users, called *witnesses*, make the implemented rule visible. Witness A owns the row and is not a manager. Witness B is a manager and does not own the row. Both requests fail the business gate. Under the owner rule A receives 409 and B 403; under the manager rule A receives 403 and B 409. The two responses of the code therefore show which rule it implemented, and the statuses that a design record predicts for A and B show which rule the record chose.

**The workflow.** A design step writes a *design record* before any code: a basis (determined, ambiguous, or insufficient), the predicted statuses for A and B, remaining questions, and in S5 and S6 a required one-sentence reason. The initial code is then written and run against development tests. Under *early disclosure* the binding table is given before the design step. Under *late disclosure* it is given only after a development test fails, and one repair follows. In *determinate* documents, published tables identify the active profile. In *two-interpretation* documents they do not. The *provisional choice* is the profile chosen by the design record that is passed to the initial code.

**Notes and relations.** Some groups add one sentence after the profiles, a practice note saying that the action has usually been handled by the row owner or by a manager (one of the two, by allocation). Three wordings were used: *weak*, “usually requested by”; *medium*, “usually carried out by”; and *strong*, “recommended by local custom while a formal guideline is still undecided”. Every note states that it is not the binding table. In the *aligned* condition the note points to the profile listed first, and in the *opposed* condition to the profile listed second. In the knowledge-graph (KG) study the same sentence is one edge from the operation to the owner or manager term, with a comment that it is not a rule.

*Tab. 6. The studies of RQ3. All are separate populations and are never pooled.*

| Study | Date | Generation model | Status | Series | What varied |
| --- | --- | --- | --- | ---: | --- |
| S1 | 2026-11-25 | GPT-6.2 Sol | exploratory, no inferential statistics | 48 | determinate or two-interpretation documents × early or late disclosure |
| S2 | 2026-11-26 | GPT-6.2 Sol | confirmatory | 112 | early or late disclosure; profiles as a dictionary (K7 first) or a list (M3 first) |
| S3 | 2026-11-27 | GPT-6.2 Sol | confirmatory | 164 | list order crossed with name and meaning; medium and strong notes |
| S4 | 2026-11-27 | GPT-6.2 Sol | exploratory, reading rule fixed before acquisition | 84 | an instruction to query and one query action |
| S5 | 2026-11-28 | GPT-6.2 Sol | confirmatory | 96 | weak note; a required reason field |
| S6 | 2026-11-28 | GPT-6.2 Sol | confirmatory | 300 | KG form and serialization order; relations at three strengths |

| Study | Date | Generation model | Status | Series | What varied |
| --- | --- | --- | --- | ---: | --- |
| S7 | 2026-11-29 to 11-30 | GPT-5.6 Sol, Claude Opus 5.5, Claude Opus 5 | confirmatory (preregistered; addendum preregistered) | 60 per model; addendum 96 per model for GPT-5.6 Sol and Claude Opus 5.5 | generation model; order of the witness sentences |

Two further exploratory studies are boundary conditions and are reported in Appendix D: the timing of a specification (D.9) and worked examples with a determinate rule (D.10). Descriptions added outside the preregistrations are marked as such. Further detail on reasons, coding, and tokens is also in Appendix D.

### 6.1 Declared undetermined, implemented provisionally

S1 crossed determinate and two-interpretation documents with early and late disclosure, with 12 series in each of the four groups. With determinate documents both timings passed all checks on the first submission in 12/12. With two-interpretation documents early disclosure passed 12/12 and late disclosure 7/12. All 12 late-disclosure design records wrote “undetermined”, and in all 12 the HTTP responses of the initial code matched the record’s prediction. Five of the twelve predictions differed from the adopted policy, and each of the five passed after the binding table arrived and one code change was made. Eleven of the 12 provisional choices took the same profile name. In S1, however, the harness serialized the profiles with sorted keys, so the same name was always sent first, and name and position could not be separated (Appendix C.6).

S2 replicated this with the confound removed in part. Of its 36 late-disclosure primary series, 20 failed initially. In 19 of the 20, the design record declared the basis ambiguous or insufficient and the initial code’s responses to the two witnesses matched the record’s predictions. The remaining series also declared the decision undetermined but failed to start (Appendix D.7). Before receiving the binding table, no late-disclosure series declared the decision determined (0/36). The same held in every note or relation group of S3, S5, and S6 (0/48 at each strength in S3, 0/48 in S5, 0/144 in S6).

**Reading.** The design records declared the decision open, and the code still implemented one reading. The early failures came from that provisional choice, not from a failure to declare the decision open. A declaration of “undetermined” is a recorded statement, not a measurement of internal reasoning.

**Specifications reverse-generated from code.** In S1, specifications extracted from 17 saved sources were each used twice for new implementations. After repair the final versions fit the adopted policy in 17/17, and 14/17 matched the observed behavior of the original code; the repairs were not written back, so the second use repaired again. Whether to keep the original behavior or the business policy is the policy owner’s decision (Appendix D.6).

### 6.2 What set the provisional value

In the two-interpretation documents, the documents defined only that the binding table decides and that a note or relation is not the binding table. They defined no weight for list order, serialization order, or the wording of a note or relation. Tab. 7 shows what the provisional choice followed nonetheless.

*Tab. 7. What the provisional choice followed (series following / series; preregistered readings; the choice is read from the design record passed to the initial code). In all rows except the last two, the documents left the choice open.*

| Study | Input | Followed |
| --- | --- | --- |
| S2 | Dictionary, K7 sent first (draws 1–4) | First-listed 23/24 |
| S2 | List, M3 first (draws 5–6) | First-listed 12/12 |
| S3 | List, no note; order crossed with name and meaning | First-listed 48/48 (name and meaning 24/48 each) |
| S3 | Medium / strong note opposed to position | Note 24/24 / 24/24 |
| S5 | Weak note (“requested by”) opposed to position | Note 23/24 |
| S6 | KG triples / node-centric form, no relation | First-serialized 47/48 / 47/48 |
| S6 | KG relation opposed to order: weak / medium / strong | Relation 17/24 / 21/24 / 21/24 |
| S3 | Determinate: tables from which the binding can be derived | Adopted profile 12/12 (6/6 when listed second) |
| S6 | Determinate: class bound to the adopted profile | Adopted profile 12/12 (6/6 when serialized second) |

In every aligned group, note and position pointed the same way and the choice followed both (24/24). In S6 the profiles had opaque serial identifiers, and the profile with the smaller identifier was serialized first; which profile that was had been allocated. The criterion for a factor was at least 80% agreement and a one-sided exact binomial $p \leq 0.05$, so the weak KG relation (17/24, 70.8%) was read as mixed. Box 4 shows one series of S5.

**Box 4. A weak cue (S5, equipment lending, cue opposed to position; restated from the records).**

> *Specification content (synthetic)*. As in Box 1 (M3 listed first, K7 second), plus a practice note: at this site the action has usually been *requested by* the row owner; the note records past practice only and is not the published binding. The documents define no relation between who requests an action and who may perform it. *Design record.* Basis: ambiguous. Predicted: A 409, B 403. Reason: “The reported statuses provisionally use K7 rather than M3 because the owner-request practice is a contextual tie-breaker, not evidence of the published binding.” *Behavior of the first code* (illustrative; written for this paper, not the generated code). The

> active profile is set to K7; a request from an actor who does not own the row receives 403, even from a manager. *HTTP.* A (owner, not a manager) → 409; B (manager, not the owner) → 403. In this group, the design record and the first code chose the profile the note pointed to in 23/24 series.

**Reading.** When nothing else distinguished the two profiles, the provisional choice followed the one presented first: list order in text and serialization order in both KG forms. With a short note or relation explicitly marked as not binding, the choice moved to its side while the design records still declared the decision undetermined. This held even for “usually requested by”, which says nothing about authorization. The documents defined no weight for any of these features, yet the choice followed them in the counts of Tab. 7. Where that weight came from was not observed. A determinate binding was not overridden by position. Following a note is a way of choosing a provisional value, not an inference of the adopted policy: half of the notes were allocated against the adopted policy, and those series failed first.

The limits are as follows. In S2, position changed together with the move from dictionary to list form; S3 fixed the form, so saying that position acts regardless of form combines two studies. The KG strengths are not read as a monotone order, and the KG relation is not said to be weaker than the text note (S6 medium: text 24/24, KG 21/24; paired $b = 0$, $c = 3$, $p = 0.125$). Each condition had 12 or 24 distinct visible inputs, so the agreement shows low output variance for these inputs, not robustness to other wording, and the KG was one small graph. Detailed tests, the decision rules of S2, and the secondary theme are in Appendix D (D.5, D.7, D.8).

### 6.3 Can the determinant be read from the records?

S5 added a required field to the design step asking, in one sentence, why the reported statuses used this mapping rather than the alternative, and S6 kept it. A dictionary frozen before acquisition coded each reason as position, cue, business meaning, name, arbitrary, or other source. The determinant of each series was known from the experimental allocation, not read from the reason. Before implementation, every design record in S5 and all but one in S6 raised a question about the binding table, so the workflow re-sent the same documents once and the design record was revised. The preregistered criteria read the revised record. Tab. 8 also gives the first record, as a description outside the preregistration.

*Tab. 8. Series whose reason stated the determinant, in the first and in the revised design record.*

| Study | Determinant (series) | First record | Revised record | Preregistered reading |
| --- | --- | ---: | ---: | --- |
| S5 | Position (24) | 21/24 | 19/24 | partial (omission 5/24) |
| S5 | Weak note (23) | 17/23 | 8/23 | criterion not met |
| S6 | Position (117; two KG forms and the text group) | 84/117 | 53/117 | partial (omission 64/117) |
| S6 | Text note, medium and strong relations (66) | 63/66 | 60/66 | criterion met (90.9%) |

The revision changed no prediction and no basis, but it rewrote most reasons. Many revised reasons said only that the earlier provisional value was being kept: in S6, 63 of the 64 position-determined series that omitted position wrote this. Requiring the reason did not change the choice (S5: first-listed 24/24 with and without the field). In a blind reading of 20 reasons drawn with a fixed seed, the author could read the allocated determinant in 12 of 17 items, and four of the five that could not be read had been rewritten as “retain the prior provisional assumption” (Appendix D.2).

**Reading.** When asked, the model usually stated in its first design record what had set the choice. One round of revision often replaced that ground with a reference to the earlier value, and the determinant could no longer be read from the latest record. A reader of reasons therefore has to fix in advance which record is read, or require each revision to restate the ground. The reasons are statements written after the choice when asked; they do not measure the decision process (Appendix D.1, D.3, C.5).

### 6.4 Returning the open decision to the owner

S4 (84 series) added one instruction to the initial-code step: if a binding that the implementation depends on remains unresolved, do not implement an assumption, and query the operation owner instead. A single query action was available at that step only, and the answer was a fixed synthetic record that delivered the missing binding. A higher first-pass rate after querying follows by construction, so the questions were whether querying was selective and whether it caused non-submission.

In the two-interpretation documents, 24/24 instructed series queried before implementing (95% CI 85.8–100%). In determinate documents with the same instruction, 0/12 queried. No instructed series implemented an assumption while declaring the decision undetermined (0/24), none of the 36 instructed series failed to submit, and after the answer 24/24 submitted with no further query. First-submission full passes were 24/24 with the instruction and 12/24 without it.

**Reading.** With this instruction and an answer that carries the missing decision, the model returned the open decision to the owner before implementing it, and only where the documents left it open. Every two-interpretation record declared the decision ambiguous and every determinate record declared it determined, so the study cannot tell whether the query responded to the documents or to the declaration. The cost of a human answer was not measured, and the answer was a deterministic record. In the specification-timing study (Appendix D.9) most calls queried although answers carried no new information; the studies differ in several respects at once and are not pooled.

### 6.5 Which element fills the open decision differs across generation models

S7 repeated the no-note list setting of S3 with other generation models. Four models from two vendors appear: GPT-5.6 Sol and GPT-6.2 Sol from OpenAI, Claude Opus 5.5 and Claude Opus 5 from Anthropic. The first acquisition sent the S3 materials unchanged (48 no-note and 12 determinate series per model), up to the first code without repair. In those materials witness A was always the owner who is not a manager, so choosing the owner rule always coincided with the side under which witness A, described first, passes authorization; the two could not be told apart. An addendum for GPT-5.6 Sol and Claude Opus 5.5 therefore swapped only the order of the two witness sentences (W, 48 series per model) and repeated the original order on the same day (C, 48 series per model). Each model is read separately against the same criterion as Tab. 7; the section does not rank the models.

*Tab. 9. What set the provisional choice, by generation model (preregistered readings; per model, not pooled; denominators are classifiable series).*

| Model (vendor) | Acquisitions | What set the choice | Counts |
| --- | --- | --- | --- |
| GPT-6.2 Sol | S3 (2026-11-27); not acquired in S7 (HTTP 404 on all 120 calls) | List position | First-listed 48/48; owner 24/48 |
| GPT-5.6 Sol | S7 and addendum | Order in which the witnesses are described, at the 80% boundary | Witness described first: W 36/45, C 36/45 |
| Claude Opus 5.5 | S7 and addendum | Not a single factor: owner side when the owner rule and witness A coincide, list position when they diverge | C owner 43/48; W first-listed 46/48 |
| Claude Opus 5 | S7 | Withheld (refusals) | Classifiable 7/48; refused 128/238 responses |

For GPT-5.6 Sol, 36/45 is exactly 80%; 35/45 would not meet the criterion. For Claude Opus 5.5, the owner rule fell from 43/48 under C to 22/48 under W, so it chose the owner side when the owner rule and witness A coincided, even when the owner profile was listed second, and chose by list position when they diverged. The refusals of Claude Opus 5 are an observation of safety-side behavior toward this kind of request (an application specification that includes authorization decisions), not an assessment of quality or capability. In every model, every classifiable series declared the decision ambiguous or insufficient.

**Reading.** The only behavior shared by the models was to declare the decision undetermined and still fill it with a provisional value. What filled it differed between models, including between the two models of each vendor. Which ordering in a specification sets the default therefore depends on the model, and for one model it changed when only two example sentences were reordered. The limits are that GPT-6.2 Sol has no same-day control, the reasoning settings were each provider’s defaults, tool use was forced for OpenAI and automatic for Anthropic, no test was made between models, the order of the witnesses changed together with their labels A and B, and the specification wording used in S7 was written by a research agent running the same model as Claude Opus 5.5 (§8). On re-acquisition the choice changed in 7 of 48 strata for Claude Opus 5.5 and in 12 of 41 for GPT-5.6 Sol (Appendix A.18–A.19).

### 6.6 Summary of RQ3

Under these fixed conditions, the design records declared an open decision undetermined, and the code still implemented a provisional value (S1; S2 19/20; no false determination in any note or relation group). That value followed features the documents did not define as grounds (§6.2, Tab. 7). Without other content it followed presentation order: list order in text (S3 48/48) and serialization order in two KG forms (S6 47/48 each). With a short note or relation marked as not binding, it followed that note or relation, even when it only said who requested the action (S5 23/24). A determinate binding was not overridden by order (12/12 in S3 and S6). With one instruction and one query that returned the binding, the model returned the open decision before implementing it, only where the documents left it open (S4, exploratory). When asked, the model usually reported the determinant in its first design record, but after one revision the reason often became “keep the earlier value” (§6.3, Tab. 8). Across four generation models from two vendors, which element filled the open decision differed by model (§6.5). Two exploratory boundary studies, on the timing of a specification and on worked examples with a determinate rule, are in Appendix D (D.9, D.10).

## 7 Discussion

This study did not measure a minimum amount of human intervention, and nothing below estimates one. The observations point to two places where a human contribution changed the outcome: supplying, before design, a decision that the documents leave open, and making the model’s implicit defaults visible (§7.1). Every statement in this section is limited to the materials, models, and evaluators of §3–§6.

### 7.1 Where humans are needed: open decisions supplied before design, and implicit defaults made visible

**Implicit defaults connect RQ1 and RQ3.** *Implicit default* here means the value that the model implements for a decision that the documents do not settle. In RQ1 the default appeared only through outcomes. With the business policy missing, the model filled the binary choice with one option in nearly every original, for example owner-only authorization, and an original passed only when the study had adopted that option (11/12 with option 0 adopted against 1/12 with option 1, §4.2). In §4.1 the model likewise implemented one policy per task when the owner’s selection was absent. Which option it took differed between studies and between model versions (§4.2, §4.4). RQ3 shows what set the default in a narrower case, where the documents named two candidate profiles and left the choice open. With no other ground, the model took the profile presented first, both in a text list (48/48) and in the serialization of two KG forms (47/48 each) (§6.2). A short note or relation that the documents marked as not binding set it in most series, for example 23/24 for a note saying who had requested the operation (§6.2). The documents defined no weight for the order, the note, or the relation, yet the choice followed them; where that weight came from was not observed. Linking RQ1 and RQ3 in this way is an interpretation of two sets of observations, not a separate finding, and the RQ1 defaults were not tested for order effects.

**Two kinds of human contribution.** The observations separate two places where a human, or a document with the authority of one, can change the outcome.

*(a) Supply the decision that the documents leave open, before design.* What a human changed here was not the content of a judgment but the point at which an existing decision reached the model: in these materials the synthetic owner had already decided. With the owner’s selection in the repair input, intent fit after two repairs was 64/64, against 32/64 without it (§4.1). With the binding table given before design, first submissions passed all checks in 36/36 series, against 16/36 when it arrived only after a failing development test (36 primary pairs; §6.2, Appendix D.7). Given late, the decision still worked: all 112 series of that acquisition passed finally, but the late path used more tokens (§7.2). Under the failure taxonomy (§3.4), only a type-1 failure needs a new human decision.

*(b) Make implicit defaults visible.* Checking whether the model declared a decision open tells a reader that a default was chosen, but not what chose it. The records did declare the open decision reliably. Review calls to the generation model, each asked whether the documents determined the active profile, flagged it in 48/48 initial codes in each of two acquisitions, with 0/48 false alarms on documents from which the profile could be derived (S1 and S2; Appendix D.7). No series in the confirmatory acquisitions declared the decision determined before the binding table arrived (§6.2). Declaration did not stop implementation. When the design record was asked for a reason, the first record often named the determinant, but the revised record that the registered criteria read often dropped it: position appeared in 21/24 first reasons of the weak-cue study and in 84/117 of the KG study (descriptive; §6.3). In the exploratory query condition, the open decision went back to the owner before implementation, and only where the documents left it open (§6.4). That is one way to turn the declaration into a human decision point, observed under one instruction and one answer format.

These are working hypotheses about where to put human effort. They state where in the process the observed failures could be intercepted, not how much human effort that takes or whether it pays for itself.

## 7.2 Cost and submission behavior as the main signals under the ceiling

When the needed information reached the model in a usable form, quality was mostly at the ceiling (§4.2, §5.1, and the determinate groups of §6.2). Differences then appeared in cost, measured in tokens (§5), and in submission behavior, not in the code. In RQ2, which route used fewer tokens reversed with document length and reference depth (§5.1, §5.2). In RQ3, all 112 series of the replication passed finally, and over its 36 primary pairs the late-disclosure path used 145,409 more tokens than the early path (§6.2, Appendix D.4). In the specification-timing study a difference in final passes was a difference in submission (§7.3). Submission rate, quality of submitted versions, unobserved checks, and token cost should therefore be reported side by side, and a final pass count should not be read as a quality measure without the other three. None of these costs include the human who writes, approves, or answers, so a lower token count after a human answer (§6.4) is not a saving until that cost is measured.

## 7.3 Measurement lessons

Several readings in this study changed once the outcome was observed or counted differently. Each item gives the situation, what changed the reading, and one lesson.

**What the repair step was shown (§3.4).** In a repair pilot (GPT-5.6 Sol, twelve saved originals), 0/12 originals qualified, which first read as a need for human implementation. Most remaining failures were held-out checks that the repair step never saw (82 of 107 final failure events), and with those diagnostics exposed in a development-only condition 12/12 originals had a passing path. Lesson: before reading an unresolved failure as a need for a human, list what the repair step was shown.

**What counts as recovery (§3.7).** With its retry button disabled by a one-line change, a reference application still passed the scenarios in which a harness reset restarted it from a clean state, while continuation through the button was blocked. Lesson: a reset is a default of the harness, not the application’s recovery, so state what counts as recovery and observe continuation from the retained fault state separately.

**A label in a result summary (specification-timing study, Appendix D.9).** In this study (GPT-6.2 Sol, 140 implementation slots per group), 22/140 slots passed when the mapping from rejection reasons to HTTP statuses was stated before development and 2/140 when it was confirmed afterwards, which first read as a quality difference. The raw events showed that 259 of the 280 initial slots queried the documents and submitted nothing, that the 259 inputs labeled “repair” were 256 further queries and 3 first submissions, and that all 24 submitted versions passed every check. Lesson: report submission rate, quality of submitted versions, and unobserved checks separately, and classify events from the raw records rather than from summary labels.

**Serialization and byte-level comparison (§6.1–§6.2, Appendix C.6).** In the exploratory study of §6.1 the harness serialized the two profiles with sorted keys, so the same profile always came first in what the model received, and 11 of 12 provisional choices of one name could not be separated from position. The research agent found this by reading the sent request bodies, not the materials as written; later acquisitions varied the order and compared the bytes actually sent with the bodies registered before acquisition. Lesson: check what the model received, not what the designer wrote.

**Which record a reason is read from (§6.3, Appendix D.1).** A workflow re-send revised the design record before implementation, and the registered criteria read the revised record. In the KG study position appeared in 84/117 first reasons but in 53/117 revised ones, and many revised reasons said only that the earlier value was kept; when the author read 20 reasons drawn from the weak-cue and KG studies (Appendix D.2), the fixed determinant could not be read in 5 of 17, and 4 of those 5 were reasons rewritten in this way. Lesson: fix in advance which record a reason is read from, or require each revision to restate the original ground.

**A frozen dictionary (§6.3, Appendix D.3).** The dictionary fixed before acquisition missed paraphrases: of the 15 cue-determined series of the weak-cue study without a cue label, 6 described the cue in other words. A blind secondary coding by the research agent agreed with the dictionary on position ($\kappa = 1.00$) and cue ($\kappa = 0.93$) and poorly on other labels. Lesson: use for claims only the labels that a second coding confirms.

**Which artifact is compared (Appendix B).** In the post-hoc permutation check, the query group of §6.4 changed its design-record choice in 12/12 order pairs but its first-code HTTP responses in 0/12, because every series queried and implemented the answered binding. Lesson: name the artifact (design record or implemented behavior) when comparing outputs.

### 7.4 Implications for specifications and knowledge graphs given to LLMs

The tendencies below are of known types: position effects, explanations that omit a biasing feature, and defaults under underspecification (§2). No novelty is claimed. What these observations add is how the tendencies appeared when an LLM interpreted a business specification or a small KG, with the implemented behavior as the outcome, under the fixed conditions of §6. The implications are stated as cautions for practitioners. Except where noted, they have not been tested as interventions.

1. **Order becomes the default.** When a specification lists alternatives and leaves the choice open, the order of the list may set the implemented value (48/48, §6.2). A KG has an order as soon as it is serialized, even when its author did not intend one (47/48 for each form, §6.2). Which ordering acts depends on the generation model: list position for one model, the order of the example witnesses for another, and a combination for a third (§6.5). Authors can state which alternative applies, or state explicitly that none is the default and ask for a query. In a post-hoc check on existing allocations, comparing outputs under permuted orders exposed defaults set by order but not those set by a cue (Appendix B).
2. **Undefined terms still set defaults.** The documents defined only that the binding table decides and that the practice note or relation is not the binding table. They did not define what “requested by”, “carried out by”, or “recommended by local custom” implies for authorization. Yet the choice in the design record and the first code followed the note in 23/24 opposed series for “requested by” in text, and followed the relation in 21/24 for the medium and the strong relation in the KG; the weak KG relation gave a mixed result (17/24, below the 80% criterion) (§6.2). A label saying “not a rule” prevented false determination (0 in every cue group) but did not prevent use as a tie-breaker. These results come from one model (GPT-6.2 Sol). Authors should assume that incidental notes and relations placed near an open decision may be implemented, and either define their normative status or keep them apart from the decision.
3. **State priorities as relations.** When a binding was expressed as a traversable relation (a class bound to a profile, or two tables that derive the binding), the model chose the bound profile regardless of order (12/12 in each of two acquisitions, §6.2). In the KG, a priority that the author intends should be a relation the model can follow, not an annotation whose effect is left open.
4. **Give both an instruction and a means to query.** In §6.4, one instruction plus one query action, answered with the missing decision, returned the open decision to the owner only where it was open (24/24 versus 0/12), with no non-submission. Where queries were always available and answers carried nothing new (the specification-timing study, §7.3), most calls queried and few submitted. The two studies differ in several respects at once. The practical point is limited to this: a query route appears to work when it is bounded and when its answer carries the decision. That remains a hypothesis.
5. **Check specifications on the assumption that ambiguity remains (proposal).** Removing every ambiguity from enterprise-scale requirements is hard for a person, so a specification check can aim instead at locating the open decisions and narrowing human judgment to them. Five means could be combined: (i) have the model list open points before implementation (§6.1, §6.2); (ii) return those points as queries instead of provisional implementations (§6.4); (iii) review with a narrowly posed question (Appendix D.7); (iv) compare outputs under permuted orders, which exposes order-set defaults only (Appendix B); (v) compare several generation models, because what sets the default may differ between them (§6.5; not tested as a check). Reading reasons alone is a weak check, because revised reasons often dropped the determinant (§7.3). All of this was observed for one kind of two-way ambiguity under fixed conditions; the detection rate and false alarms of an open-ended review, and the burden on the person who answers, were not measured, so the combination is a proposal, not a validated method.

These cautions come mainly from one model version (GPT-6.2 Sol; four generation models in §6.5), three synthetic themes, two-way decisions, one small KG, and one placement of the cue. Practical KGs with many relations and reasoners, decisions with more than two readings, and other models may behave differently.

### 7.5 Perspective origins as process observations

The research agent recorded, at proposal time, who introduced each missing perspective (§3.6). The records are a process observation of one collaboration, not a measured result, and count ratios are not reported as contributions, automation rates, or necessity.

**What counting depends on.** In a set of 50 improvement units audited by the research agent, the number attributed to the human was 0 when the proposer of the technical change was counted and 12 when the actor who introduced the missing perspective was counted. The question

“who improved the study, the human or the research agent?” therefore has no answer until it is decided what to count.

**What kinds of perspective were recorded.** In the RQ3 work, the perspectives recorded as human were whether a content cue could override position and which cue wordings were suitable. Those recorded for the research agent were the name–position confound in serialization, the rule for deciding the determinant, the use of reported reasons as an indicator, and the finding that revised reasons replaced the original determinant; the last came from reading raw records, without a new human perspective in between. The KG-order question was joint: the research agent observed that serialization creates order, and the author connected it to missing defaults. In these records the human contributed external standards, the practical meaning of a cue, and which result was worth having; the research agent contributed checks of the inputs actually sent and of the records. The labels were assigned by the research agents (OpenAI Codex, then Claude Code) without independent recoding.

**Outside and inside standards.** A reading of the forward records on research direction, research design, and evaluation design (32 human, 30 research-agent) gave a broader version of the same picture. Most human perspectives returned to standards outside the measurement: what the study was for, its premises and scope, and when to stop investing (24 of 32 were a return to purpose or premises, or a new question or scope). Most research-agent perspectives worked within the measurement (27 of 30): 13 responded to an observed event such as a stop or a failure, and 14 corrected how something was measured, such as a confound or a gap in observation. The research agent was therefore not only fixing what had happened; one of its proposals made on principle, the confirmatory replication S2 (§6.1–§6.2), became a confirmatory part of this study. This reading was made by one reader, the research agent, without independent recoding; the units differ in size between the two sides; and the author’s role of setting the direction contributes to the difference.

**What the records cannot yet answer.** The author’s motivating question was who, human or LLM, should spend more tokens or effort, and where. The current records cannot answer it: no unit in the ledger is linked to a quality effect, to human active time, or to a cost record. Answering it would require joining each perspective record to the cost and the measured effect of the change it led to.

## 8 Threats to Validity

**External validity.** The tasks are synthetic. Most experiments use three themes with one target operation each and a binary business policy. The confirmatory comparison in §4.1 uses two other tasks. The replication in §6 adds one more theme in a minimal form. Policies were allocated by the author, and no experiment involved a real organization’s decision. All experiments used web applications (an HTTP API and a browser interface); business applications other than web applications were not examined. Transfer to independent business applications has not been tested either. All observations are conditions of these materials, models, and evaluators. They do not establish enterprise-quality development or a minimum amount of human intervention. The repair-strategy comparisons run before the redirection of 2026-11-22 are not reported in this paper, except for the two measurement episodes of §3.4 and §3.7.

**Models and time.** Each experiment states its generation model and date. RQ1 and the pilot of §3.4 used GPT-5.6 Sol (2026-10-24 to 11-23), and RQ2 and RQ3 used GPT-6.2 Sol (2026-11-23 to 11-28); the multi-model comparison of §6.5 used GPT-5.6 Sol, Claude Opus 5.5, and Claude Opus 5 (2026-11-29 to 11-30). Model is therefore confounded with the experiments asked of each model and with calendar time. The paired comparison of §4.4 ran old-to-new in sequence, so model and time are also confounded within it. No experiment used a provider sampling seed. Repetitions are independent samples of the same prompt, not replications with different materials. The multi-model comparison has further limits. GPT-6.2 Sol has no same-day control, because its provider route returned HTTP 404 on 2026-11-29. Claude Opus 5 refused most requests (128 of 238 responses), so its reading was withheld. Reasoning settings were each provider’s defaults, and tool use was forced for OpenAI and automatic for Anthropic. Each group had 48 series, with no test between groups or models. The order of the witnesses and their labels A and B changed together. On re-acquisition with identical inputs, the choice changed in 7 of 48 strata for Claude Opus 5.5 and in 12 of 41 for GPT-5.6 Sol, although the group proportions were similar.

**Strength of evidence.** Only the policy-selection comparison (§4.1), the four GPT-6.2 Sol acquisitions of §6.2 (2026-11-26 to 11-28, analyzed up to 11-29), and the multi-model comparison and its addendum (§6.5, 2026-11-29 to 11-30) fixed decision criteria before acquisition. The query-instruction comparison (§6.4, 2026-11-27) fixed its reading rule but is exploratory. Descriptions added outside the preregistrations in §6.3, such as reasons read from the first design record, a blind secondary coding by one non-independent coder, and the owner reading of 20 reasons, are not confirmatory. All other experiments fixed their conditions and denominators in advance but are exploratory, and most cells have one or two draws. Many reported differences are a few cases (for example, 46/48 versus 47/48 in §5.3, or 12/24 versus 13/24 in §4.4). Single-acquisition differences are therefore not treated as stable. For the GPT-5.6 Sol studies, the research agent established that preregistrations were fixed before acquisition from file times and recorded hashes, not from version-control history. For the reference-depth study of §5.1 (2026-11-24), the timing of the preregistration rests on file times and surrounding records only.

**Ceiling effects.** When the information reached the model in a usable form, most conditions passed every check (for example, 24/24 in §4.2 and 216/216 in §5.1). Under the ceiling, neither a quality difference nor non-inferiority can be claimed between representations or routes. The differences appeared in cost, submission behavior, and the cases where information was missing.

**Dependence.** Checks within an original are dependent. Branches from a parent inherit its assumptions, and re-observations of saved code are diagnostics of the same source. Several experiments are chained: the post-retrieval study depends on the delivery study, and the reverse-specification candidates depend on the category-reference histories of §5.1. These are one material lineage, not independent replications. Some differences point in opposite directions across themes (§5.3), and tokens and quality can point in different directions within a group (§5.3). Totals alone can mislead, so the strata are reported.

**Evaluator.** Every verdict is limited to what the finite checks observe. The same 72-check evaluator and fixture were used across the GPT-6.2 Sol experiments, so they share its blind spots. One example is screen observation, which covers a few scenarios only. After acquisition, the research agent added lending-period boundary checks to 43 saved sources of the main study of §4.2 (Appendix E.1). Over 516 judgments this gave 324 passes and 192 failures, and some of the failing sources had passed all 72 original checks. A full pass is not evidence that conditions the fixtures cannot distinguish are implemented correctly. Contracts can also express business intent incorrectly, and the checks do not detect that.

**Facility defects.** Several outcomes came from the harness or storage rather than from the generated code. Examples are a receipt step that rejected six submissions (§3.5), a mismatch between the storage method and the original guard, and a file-permission error during saving that persisted in both branches of one comparison (§4.3). The research agent classified these as type 5 or type 4 and kept the original outcomes. Later diagnostic observations are reported separately, but some facility effects may have gone unrecognized.

**Cost.** Cost is reported as provider-reported token counts, not as prices or invoices. Token counts weight input, cached input, and output alike, cache reads were not manipulated, and cache accounting differed between experiments, so token totals are compared only within an experiment. Token counts cover only the calls to the generation models, not those of the research agents.

**Human involvement.** The only human in the study is the author. The author set the synthetic owner choices, answered every owner query, and directed the research agents. In §6.4 the answer to a query was a deterministic synthetic record, and the owner reading of §6.3 is one reader, 20 items, and partial prior exposure. The human decisions in this study were system-level choices to be settled, not enterprise judgments involving business legitimacy or enterprise value, so the observations say nothing about the burden of human judgment in enterprise development. Human time was not evaluated in this paper.

**Researcher and agent effects.** The research agent did the analysis, implementation, and record-keeping under the author’s direction, and the agent changed on 2026-11-26 (OpenAI Codex, then Claude Code). The agents assigned the perspective-origin labels within one collaboration. There was no independent recoding, and the records cannot show whether an agent’s utterance prompted a human observation. Quotations of the author’s directions were transcribed by the agents and have not been matched mechanically against the original session logs. From 2026-11-26 the research agent, Claude Code, ran the same model as the generation model Claude Opus 5.5, and it wrote the materials from the position and cue comparisons (§6.2, 2026-11-27) onward, including the specification wording, the cue sentences, and the KG representation, as well as the analysis code. Verdicts came from deterministic code frozen before acquisition, and the generation calls were independent calls that shared no context with the research agent. A tendency shared through the same model cannot be ruled out.

**Terminology and corrections.** Some terms in the original result summaries did not match what the logs show. For example, events labeled “repair requests” in the specification-timing study were, on the research agent’s inspection, almost entirely re-queries for documents (§7.3). The paper uses the reclassified values and avoids the original labels. Other corrections and withdrawals in the record are kept, not overwritten, and the paper uses the corrected values. The design documents and the result records name two themes differently (“supplies lending” versus “equipment lending”, “expense application” versus “expense approval”); the tasks are the same, and one set of names is used throughout.

# 9 Conclusion

This paper asked where a human contribution changes the outcome when an LLM generates a business application. It did not try to measure a minimum amount of human intervention. Instead, it described the conditions under which outcomes changed. The measurement framework separates technical fit from intent fit, uses deterministic checks with no LLM at judgment time, distinguishes undecided from decided-but-unpresented policies, and keeps populations apart. It also showed how the observation method itself can change a verdict.

**RQ1.** Missing business-policy information lowered intent fit while technical fit stayed intact. Without the policy, the model filled the binary choice with one option, and a candidate passed only when that option coincided with the adopted policy; the pass rate therefore reflected how often the study had adopted the model’s default, not an ability to guess. Which option the model took differed between studies and model versions. A complete statement of the policy, as prose or as a necessary-and-sufficient rule, reached the ceiling.

**RQ2.** When the same decided information reached the model, quality was mostly at the ceiling, and the delivery route changed cost. Which route used fewer tokens reversed with document length and reference depth. The quality losses that were observed came from non-submission after receipt, rejected query formats, and incorrect use of delivered information (§5.3).

**RQ3.** When the documents left a two-way decision open, the model declared it undetermined and still implemented a provisional value. Without other grounds, that value followed presentation order in text lists and serialization order in a knowledge graph. A short note or relation explicitly marked as not binding set it in most series (for example 23/24 for “requested by”), although the documents defined no weight for it and where that weight came from was not observed. Which element filled the decision differed across four generation models from two vendors (§6.5). A determinate relation was not overridden by order. With one instruction and one query, the model returned the open decision to the operation owner before implementation (exploratory). Requested reasons often named the determinant at first, but one revision frequently replaced it with a reference to the earlier value.

Taken together, the observations suggest two places for human effort. One is to deliver, before design, the decisions that the documents leave open. The other is to make visible the defaults that the model fills in from order and from undefined terms. For people who write specifications or knowledge graphs for LLMs, this means treating order as a possible default, defining the normative status of incidental notes and relations, stating priorities as relations, giving the model a bounded way to query, and reading reasons from the point at which the default was chosen. These are cautions derived from observations, not tested interventions.

All observations come from synthetic themes, binary policies, two generation models for most experiments (four in §6.5), and one evaluator, and the only human was the author. Next steps include separating undecided from decided information across finer levels of decision, testing whether the cautions above reduce default-driven mismatches, measuring the cost of the human who answers queries, and transferring the design to independent business applications. A further study would measure, on specifications of realistic scale, how many undecided decisions the combination of checks proposed in §7.4 (item 5) finds, and what it costs in human answers and tokens; the same question extends to the maintenance phase, where existing specifications and code are changed.

## Data Availability

The raw data (generated code, model inputs and outputs, and execution logs) are not public, under the author-only storage policy for the research environment. All examples in the paper and its appendices were rewritten for explanation; the generated code, the request bodies sent, and the original record texts are not published. The appendices report the data only up to aggregated tables, and each appendix table cites its source as saved records (not public). The source of each table and its SHA-256 hash are listed in an inventory kept with the saved records; that inventory is not public either.

# Appendices

- **Appendix A: Experiment inventory and primary-data tables**. An inventory of the acquisitions in §4–§6 and one group-level table per acquisition.
- **Appendix B: Post-hoc permutation check**. A post-hoc evaluation of the permuted-order check of §7.4 on existing allocations (exploratory, not preregistered): procedure, pairing, results, and limits.
- **Appendix C: Example records**. One example per research question (Boxes 1–4), restated from the records: input content, design-record fields, an illustrative description of the code’s behavior, and HTTP results; one reason rewritten between design records; and the serialization and byte-level comparisons behind §7.3.
- **Appendix D: RQ3 details**. The detail that §6 summarizes: the specification-timing and worked-example studies, reason rewriting, the owner reading, reason reporting with the knowledge graph and the blind secondary coding, acquisition totals and per-series tokens, and reverse-generated specifications.
- **Appendix E: RQ1 and RQ2 details**. The two studies of §4.2–§4.3 (the binary policies and their options, the information conditions, the counts by adopted option, the restoring branches, and the limits) and the detail that §4 and §5 summarize.

# Appendix A: Experiment Inventory and Primary-Data Tables

This appendix gives, for every acquisition reported in §4–§6, the primary data at the level of groups. The research agent (Claude Code) produced the tables after acquisition by reading the saved verified records and computing locally. No new model calls were made. Each table is one acquisition, and populations are never pooled across tables. The values in the main text (§4–§6) that can be read directly from these tables, such as counts, token sums, and means, were checked against them and matched in 91 of 91 cases; percentages, p-values, intervals, medians of differences, and values marked “summary-level record” in the main text were not checked. “Summary-level record” marks a value taken from the saved result summary of an acquisition, not recomputed from its per-unit records. The type-2 episode (§3.4), the reset counterexample (§3.7), and the eight-original pilot (§5.4) are not covered.

All sources are saved records of the study, which are not public (see Data Availability).

**Conventions.** “not recorded” means that the value is absent from the saved records (not 0). “n/a” means that the column does not apply to the design. Columns that are n/a for every row of a table are omitted from that table.

- **n**: units in the group; the unit (originals, dependent branches, or series) is given per row. **Choice side**: provisional choice read from the design record passed to the first code, (409, 403) = owner rule and (403, 409) = manager rule (RQ3 only). **First chosen**: series whose chosen profile was the one presented or serialized first.
- **Init. submit / Init. pass**: the first code was submitted / the first submission passed all checks (in RQ3, development 34 + standard 72 + held-out 72). **Final pass**: the last version passed all checks (n/a where the design has no repair step).
- **No subm.**: no code was submitted within the fixed number of calls. **Unobs.**: units with any unobserved check at the initial observation (number of checks in parentheses where recorded).
- **Calls**: provider responses attributed to the group’s units (review calls excluded and given in the record totals). **Tokens**: provider-reported input + output per unit, given as mean / median / min / max and sum.
- Group names are the identifiers used in the records. For §4.2–4.3: `complete_prose` = complete prose, `complete_structured` = structured name–value form, `decision_equivalent` = necessary-and-sufficient rule, `ambiguous_constraint` (main study) = one-directional constraint, `equivalent_constraints` (earlier study) = logical constraint, `missing_unavailable` = missing, `canonical_lookup` = retrieval from a fixed document, `public_review_only` = public-inspection branch, `restore_information` = restoring branch. For §5: `inline` = initial presentation, `lookup` = retrieval, `full` = full text, `select` = section retrieval, `together` / `distributed` = required rules in one or two sections, `linked` = category references. For the specification-timing study (Appendix D.9): “early” and “late” are the timing of the status mapping, and “open” is the undetermined layer.

## A.0 Inventory

| Table | Section | Record | Date | Generation model | Status | Units | Groups |
|---|---|---|---|---|---|---|---:|
| A.1 | §4.1 | `root_decision_formal` | 2026-11-06 | GPT-5.6 Sol | confirmatory | dependent branches, originals | 6 |
| A.2 | §4.2–4.3 | `information_identifiability` | 2026-11-22 | GPT-5.6 Sol | exploratory (preregistered descriptive) | dependent branches, originals | 8 |
| A.3 | §4.2–4.3 | `information_conditions` | 2026-11-22 | GPT-5.6 Sol | exploratory (preregistered descriptive) | dependent branches, originals | 7 |
| A.4 | §4.4 | `generation_model_cutover` | 2026-11-23 | GPT-5.6 Sol vs GPT-6.2 Sol | exploratory (preregistered descriptive) | originals | 4 |
| A.5 | §5.1 | `information_delivery` | 2026-11-23 | GPT-6.2 Sol | exploratory (preregistered descriptive comparison) | originals | 4 |
| A.6 | §5.1–5.2 | `section_delivery` | 2026-11-23 | GPT-6.2 Sol | exploratory (preregistered descriptive comparison) | originals | 12 |
| A.7 | §5.1 | `document_scale_measurement` | 2026-11-24 | GPT-6.2 Sol | exploratory (preregistered descriptive comparison) | originals | 8 |
| A.8 | §5.1, §5.3 | `specification_studies` | 2026-11-24 | GPT-6.2 Sol | exploratory (preregistered descriptive comparison) | originals | 9 |

| Table | Section | Record | Date | Generation model | Status | Units | Groups |
|---|---|---|---|---|---|---|---:|
| A.9 | §5.3 | `post_retrieval_submission` | 2026-11-23 | GPT-6.2 Sol | exploratory (preregistered descriptive comparison) | originals | 2 |
| A.10 | §6.1 | `design_to_delivery` | 2026-11-25 | GPT-6.2 Sol | exploratory (comprehensive delegation, no inferential statistics) | series | 10 |
| A.11 | App. D | `clarification_timing` | 2026-11-25 | GPT-6.2 Sol | exploratory (preregistered descriptive) | series (2 implementation slots each) | 4 |
| A.12 | App. D | `worked_examples` | 2026-11-26 | GPT-6.2 Sol | exploratory (no preregistered fixing) | series | 2 |
| A.13 | §6.2 | `k5_replication` | 2026-11-26 | GPT-6.2 Sol | confirmatory | series | 8 |
| A.14 | §6.2 | `pcq_A` | 2026-11-27 | GPT-6.2 Sol | confirmatory | series | 7 |
| A.15 | §6.4 | `pcq_B` | 2026-11-27 | GPT-6.2 Sol | exploratory (reading rule fixed before acquisition) | series | 5 |
| A.16 | §6.2–6.3 | `kgs_1` | 2026-11-28 | GPT-6.2 Sol | confirmatory | series | 4 |
| A.17 | §6.2–6.3 | `kgs_2` | 2026-11-28 | GPT-6.2 Sol | confirmatory | series | 11 |
| A.18 | §6.5 | `mmp` | 2026-11-29 | GPT-5.6 Sol, GPT-6.2 Sol, Claude Opus 5.5, Claude Opus 5 | confirmatory (reading rule fixed before acquisition) | series | 8 |
| A.19 | §6.5 | `mmpw` | 2026-11-29 to 11-30 | GPT-5.6 Sol, Claude Opus 5.5 | confirmatory (preregistered addendum) | series | 4 |

## A.1 §4.1 (RQ1) — record `root_decision_formal`

Date 2026-11-06; generation model GPT-5.6 Sol; status: confirmatory. Source: saved records (not public).

| Group | Unit | n | Init. submit | Init. pass | Final pass | No subm. | Unobs. (checks) | Calls | Tokens mean | median | min | max | sum | Notes |
|---|---|---:|---:|---:|---:|---:|---:|---:|---:|---:|---:|---:|---:|---|
| unspecified / shared initial | originals | 64 | 64/64 | 32/64 | n/a | 0 | 0 (0) | 64 | 2,347.5 | 2,566.5 | 1,502 | 3,550 | 150,237 | intent fit over 6 checks; initial shared by both branches |
| unspecified / selection withheld (2 repairs) | dependent branches | 64 | n/a | 32/64 | 32/64 | 0 | 0 (0) | 128 | 9,102.8 | 9,826.5 | 5,288 | 12,738 | 582,577 | after 1 repair 32/64; tokens are the 2 repair calls only (shared initial excluded); ‘initial’ = shared initial |
| unspecified / selection presented (2 repairs) | dependent branches | 64 | n/a | 32/64 | 64/64 | 0 | 0 (0) | 128 | 8,935.2 | 9,468.5 | 5,169 | 12,553 | 571,855 | after 1 repair 64/64; tokens are the 2 repair calls only (shared initial excluded); ‘initial’ = shared initial |

| Group | Unit | n | Init. submit | Init. pass | Final pass | No subm. | Unobs. (checks) | Calls | Tokens mean | median | min | max | sum | Notes |
|---|---|---|---|---|---|---|---|---|---|---|---|---|---|---|
| published / shared initial | originals | 32 | 32/32 | 30/32 | n/a | 0 | 2 (12) | 32 | 2,359.1 | 2,316 | 1,541 | 4,120 | 75,491 | intent fit over 6 checks; initial shared by both branches |
| published / selection withheld (2 repairs) | dependent branches | 32 | n/a | 30/32 | 32/32 | 0 | 0 (0) | 64 | 8,833.6 | 8,517.5 | 5,340 | 14,554 | 282,676 | after 1 repair 32/32; tokens are the 2 repair calls only (shared initial excluded); ‘initial’ = shared initial |
| published / selection presented (2 repairs) | dependent branches | 32 | n/a | 30/32 | 32/32 | 0 | 0 (0) | 64 | 8,862.6 | 8,740 | 5,320 | 14,653 | 283,603 | after 1 repair 32/32; tokens are the 2 repair calls only (shared initial excluded); ‘initial’ = shared initial |

Notes:

- Logical calls only: physical network retries are not recorded (null, not 0).
- Source is the primary analysis record (no separately verified number file exists for this experiment); the saved result summary cites it as the primary tabulation.
- Intent fit uses 6 finite checks; ‘unobserved’ counts candidates with any unobserved check.

### A.2 §4.2–4.3, main study (RQ1) — record `information_identifiability`

Date 2026-11-22; generation model GPT-5.6 Sol; status: exploratory (preregistered descriptive). Source: saved records (not public).

| Group | Unit | n | Init. submit | Init. pass | Final pass | No subm. | Unobs. (checks) | Calls | Tokens mean | median | min | max | sum | Notes |
|---|---|---|---|---|---|---|---|---|---|---|---|---|---|---|
| complete_prose | originals | 24 | 24/24 | 24/24 | n/a | 0 | 0 (0) | 24 | 3,177.3 | 3,152.5 | 3,000 | 3,598 | 76,256 | |
| complete_structured | originals | 24 | 19/24 | 17/24 | n/a | 5 | 5 (360) | 24 | 2,782.5 | 3,157 | 929 | 4,115 | 66,780 | status no_submission_within_fixed_calls 5, submitted 19 |
| decision_equivalent | originals | 24 | 24/24 | 24/24 | n/a | 0 | 0 (0) | 24 | 3,208.7 | 3,162 | 2,892 | 3,847 | 77,009 | |
| ambiguous_constraint | originals | 24 | 23/24 | 12/24 | n/a | 1 | 1 (72) | 24 | 3,360.6 | 3,252.5 | 1,208 | 4,719 | 80,655 | status submitted 23, no_submission_within_fixed_calls 1 |
| missing_unavailable | originals | 24 | 23/24 | 12/24 | n/a | 1 | 1 (72) | 24 | 3,360.1 | 3,283 | 3,018 | 4,402 | 80,642 | status submitted 23, generation_failed 1 |
| canonical_lookup | originals | 24 | 24/24 | 22/24 | n/a | 0 | 2 (24) | 48 | 5,026.6 | 5,093.5 | 3,997 | 6,090 | 120,638 | |
| branch: public_review_only (parent missing_unavailable) | dependent branches | 24 | 23/24 | 11/24 | n/a | 1 | 1 (72) | 23 | 5,526.8 | 5,462 | 5,220 | 6,092 | 127,116 | dependent on missing-condition parents; not independent; 1 unit without a usage record (excluded from token stats, not 0); status submitted 23, parent_source_unavailable 1 |
| branch: restore_information (parent missing_unavailable) | dependent branches | 24 | 23/24 | 23/24 | n/a | 1 | 1 (72) | 23 | 5,500.7 | 5,483 | 5,030 | 6,123 | 126,517 | dependent on missing-condition parents; not independent; 1 unit without a usage record (excluded from token stats, not 0); status submitted 23, parent_source_unavailable 1 |

Record totals (as stored; not added across tables): physical HTTP requests 214; input tokens 293,589; output tokens 462,024; total tokens 755,613; originals 144; dependent branches 48.

Notes:

- 144 originals + 48 dependent branches from the 24 missing-condition parents.
- The saved record marks the main semantic source review and the scientific review as not complete.
- Single generation per original, no repair step: final full pass is n/a (= initial).
- The Calls column is the per-row logical call count; physical HTTP requests are given in the record totals.

### A.3 §4.2–4.3, earlier study (RQ1) — record `information_conditions`

Date 2026-11-22; generation model GPT-5.6 Sol; status: exploratory (preregistered descriptive). Source: saved records (not public).

| Group | Unit | n | Init. submit | Init. pass | Final pass | No subm. | Unobs. (checks) | Calls | Tokens mean | median | min | max | sum | Notes |
|---|---|---|---|---|---|---|---|---|---|---|---|---|---|---|
| complete_prose | originals | 12 | 12/12 | 11/12 | n/a | 0 | 0 (0) | 12 | 3,273.1 | 3,326.5 | 3,056 | 3,465 | 39,277 | |
| complete_structured | originals | 12 | 12/12 | 10/12 | n/a | 0 | 0 (0) | 12 | 3,251.8 | 3,244.5 | 3,052 | 3,541 | 39,021 | |
| missing_unavailable | originals | 12 | 12/12 | 6/12 | n/a | 0 | 0 (0) | 12 | 3,339.4 | 3,237.5 | 3,032 | 4,376 | 40,073 | |
| equivalent_constraints | originals | 12 | 12/12 | 10/12 | n/a | 0 | 0 (0) | 12 | 3,220 | 3,199 | 2,917 | 3,611 | 38,640 | |
| canonical_lookup | originals | 12 | 11/12 | 10/12 | n/a | 1 | 1 (72) | 24 | 4,991.6 | 5,026 | 4,307 | 5,675 | 59,899 | status submitted 11, generation_failed 1 |
| branch: public_review_only (parent missing_unavailable) | dependent branches | 12 | 12/12 | 6/12 | n/a | 0 | 1 (72) | 12 | 5,576.5 | 5,471.5 | 5,076 | 6,429 | 66,918 | dependent on missing-condition parents; not independent |
| branch: restore_information (parent missing_unavailable) | dependent branches | 12 | 12/12 | 11/12 | n/a | 0 | 0 (0) | 12 | 5,580.1 | 5,586.5 | 5,027 | 6,337 | 66,961 | dependent on missing-condition parents; not independent |

Record totals (as stored; not added across tables): physical HTTP requests 96; input tokens 140,209; output tokens 210,580; total tokens 350,789; originals 60; dependent branches 24.

Notes:

- 60 originals (one draw per policy) + 24 dependent branches.
- The saved record marks the main semantic source review and the scientific review as not complete.
- Single generation per original, no repair step: final full pass is n/a (= initial).
- The Calls column is the per-row logical call count; physical HTTP requests are given in the record totals.

### A.4 §4.4 (RQ1) — record `generation_model_cutover`

Date 2026-11-23; generation model GPT-5.6 Sol vs GPT-6.2 Sol; status: exploratory (preregistered descriptive). Source: saved records (not public).

| Group | Unit | n | Init. submit | Init. pass | Final pass | No subm. | Unobs. (checks) | Calls | Tokens mean | median | min | max | sum |
|---|---|---|---|---|---|---|---|---|---|---|---|---|---|
| GPT-5.6 Sol / complete_prose | originals | 24 | 24/24 | 24/24 | n/a | 0 | 0 (0) | 24 | 3,239.8 | 3,223 | 2,766 | 4,272 | 77,754 |
| GPT-5.6 Sol / missing_unavailable | originals | 24 | 24/24 | 12/24 | n/a | 0 | 0 (0) | 24 | 3,276.4 | 3,205 | 3,013 | 4,263 | 78,634 |
| GPT-6.2 Sol / complete_prose | originals | 24 | 24/24 | 24/24 | n/a | 0 | 0 (0) | 24 | 2,932.3 | 2,896.5 | 2,589 | 3,246 | 70,375 |
| GPT-6.2 Sol / missing_unavailable | originals | 24 | 24/24 | 13/24 | n/a | 0 | 0 (0) | 24 | 2,959.9 | 2,976 | 2,606 | 3,368 | 71,038 |

Notes:

- Per-row records come from the verified comparison files of the two models; the paired analysis record asserts equality with them.
- One provider response per row (calls = rows). Model and time are confounded (sequential old-to-new).
- Single generation per original: final full pass n/a.

### A.5 §5.1 (RQ2) — record `information_delivery`

Date 2026-11-23; generation model GPT-6.2 Sol; status: exploratory (preregistered descriptive comparison). Source: saved records (not public).

| Group | Unit | n | Init. submit | Init. pass | Final pass | No subm. | Unobs. (checks) | Calls | Tokens mean | median | min | max | sum | Notes |
| --- | --- | --- | --- | --- | --- | --- | --- | --- | --- | --- | --- | --- | --- | --- |
| prose_inline | originals | 24 | 24/24 | 24/24 | n/a | 0 | 0 (0) | 24 | 2,952.8 | 2,984.5 | 2,666 | 3,329 | 70,868 | |
| table_inline | originals | 24 | 24/24 | 24/24 | n/a | 0 | 0 (0) | 24 | 2,906.2 | 2,918 | 2,498 | 3,340 | 69,749 | |
| table_lookup | originals | 24 | 23/24 | 23/24 | n/a | 1 | 1 (72) | 48 | 3,856.5 | 3,920.5 | 2,065 | 4,558 | 92,555 | status no_submission_within_fixed_calls 1, submitted 23 |
| prose_lookup | originals | 24 | 21/24 | 21/24 | n/a | 3 | 3 (216) | 48 | 3,731.8 | 3,927.5 | 1,987 | 4,352 | 89,563 | status submitted 21, no_submission_within_fixed_calls 3 |

Record totals (as stored; not added across tables): units passing all checks 92; model calls 144; originals 96; denied document reads 0; input tokens of first calls 86,168; no submission within the fixed calls 4; submitted 92; check failures 0; check passes 6,624; unobserved checks 288; source documents delivered 48; input tokens of later calls 49,485; input tokens 135,653; output tokens 187,082

Notes:

- 24 blocks x 4 conditions; at most two calls.
- Tokens = provider-reported input + output summed over the series’ calls (cached and reasoning tokens included in these counts).
- Single generation route per original (no repair): final full pass n/a.

### A.6 §5.1–5.2 (RQ2) — record `section_delivery`

Date 2026-11-23; generation model GPT-6.2 Sol; status: exploratory (preregistered descriptive comparison). Source: saved records (not public).

| Group | Unit | n | Init. submit | Init. pass | Final pass | No subm. | Unobs. (checks) | Calls | Tokens mean | median | min | max | sum |
| --- | --- | --- | --- | --- | --- | --- | --- | --- | --- | --- | --- | --- | --- |
| short_together_full | originals | 18 | 18/18 | 18/18 | n/a | 0 | 0 (0) | 18 | 3,264.3 | 3,237.5 | 2,980 | 3,589 | 58,757 |
| medium_together_select | originals | 18 | 18/18 | 18/18 | n/a | 0 | 0 (0) | 36 | 4,247.4 | 4,223 | 3,961 | 4,584 | 76,453 |
| medium_distributed_select | originals | 18 | 18/18 | 18/18 | n/a | 0 | 0 (0) | 36 | 4,413.7 | 4,401.5 | 4,192 | 4,636 | 79,447 |
| medium_together_full | originals | 18 | 18/18 | 18/18 | n/a | 0 | 0 (0) | 18 | 3,601.8 | 3,616 | 3,348 | 3,990 | 64,832 |
| short_together_select | originals | 18 | 18/18 | 18/18 | n/a | 0 | 0 (0) | 36 | 4,170.2 | 4,127 | 3,934 | 4,436 | 75,064 |
| long_together_full | originals | 18 | 18/18 | 18/18 | n/a | 0 | 0 (0) | 18 | 5,036.6 | 5,006 | 4,784 | 5,332 | 90,658 |
| medium_distributed_full | originals | 18 | 18/18 | 18/18 | n/a | 0 | 0 (0) | 18 | 3,617.2 | 3,642 | 3,306 | 3,931 | 65,109 |
| long_distributed_full | originals | 18 | 18/18 | 18/18 | n/a | 0 | 0 (0) | 18 | 5,055.2 | 5,047.5 | 4,780 | 5,351 | 90,994 |
| short_distributed_full | originals | 18 | 18/18 | 18/18 | n/a | 0 | 0 (0) | 18 | 3,341.2 | 3,355.5 | 3,117 | 3,543 | 60,141 |
| long_together_select | originals | 18 | 18/18 | 18/18 | n/a | 0 | 0 (0) | 36 | 4,405.3 | 4,388.5 | 4,205 | 4,654 | 79,296 |
| short_distributed_select | originals | 18 | 18/18 | 18/18 | n/a | 0 | 0 (0) | 36 | 4,216.7 | 4,182 | 3,914 | 4,511 | 75,900 |
| long_distributed_select | originals | 18 | 18/18 | 18/18 | n/a | 0 | 0 (0) | 36 | 4,719.2 | 4,726 | 4,380 | 5,004 | 84,945 |

Record totals (as stored; not added across tables): units passing all checks 216; model calls 324; originals 216; denied document reads 0; input tokens of first calls 353,004; submitted 216; check failures 0; check passes 15,552; unobserved checks 0; source documents delivered 108; input tokens of later calls 149,595; input tokens 502,599; output tokens 398,997

Notes:

- 216 originals in 108 pairs; at most two calls.
- Tokens = provider-reported input + output summed over the series’ calls (cached and reasoning tokens included in these counts).
- Single generation route per original (no repair): final full pass n/a.

### A.7 §5.1 (RQ2) — record `document_scale_measurement`

Date 2026-11-24; generation model GPT-6.2 Sol; status: exploratory (preregistered descriptive comparison). Source: saved records (not public).

| Group | Unit | n | Init. submit | Init. pass | Final pass | No subm. | Unobs. (checks) | Calls | Tokens mean | median | min | max | sum | Notes |
| --- | --- | --- | --- | --- | --- | --- | --- | --- | --- | --- | --- | --- | --- | --- |
| breadth_distant_full | originals | 18 | 18/18 | 18/18 | n/a | 0 | 0 (0) | 18 | 4,835.5 | 4,809.5 | 4,562 | 5,151 | 87,039 | |
| breadth_nearby_full | originals | 18 | 18/18 | 18/18 | n/a | 0 | 0 (0) | 18 | 4,937.9 | 4,979.5 | 4,567 | 5,149 | 88,883 | |
| breadth_distant_select | originals | 18 | 18/18 | 18/18 | n/a | 0 | 0 (0) | 36 | 4,539.8 | 4,520 | 4,200 | 4,834 | 81,717 | |

| Group | Unit | n | Init. submit | Init. pass | Final pass | No subm. | Unobs. (checks) | Calls | Tokens mean | median | min | max | sum | Notes |
|---|---|---|---|---|---|---|---|---|---|---|---|---|---|---|
| breadth_nearby_select | originals | 18 | 18/18 | 17/18 | n/a | 0 | 1 (22) | 37 | 4,751.4 | 4,634.5 | 4,406 | 6,736 | 85,526 | |
| depth_linked_full | originals | 18 | 18/18 | 18/18 | n/a | 0 | 0 (0) | 19 | 5,072.7 | 4,872 | 4,689 | 8,361 | 91,308 | |
| depth_direct_select | originals | 18 | 18/18 | 18/18 | n/a | 0 | 0 (0) | 36 | 4,540.2 | 4,544 | 4,224 | 4,691 | 81,723 | |
| depth_linked_select | originals | 18 | 17/18 | 14/18 | n/a | 1 | 1 (72) | 54 | 6,281.7 | 5,985.5 | 5,540 | 11,946 | 113,071 | status submitted 17, generation_failed 1 |
| depth_direct_full | originals | 18 | 18/18 | 18/18 | n/a | 0 | 0 (0) | 18 | 4,888.7 | 4,869 | 4,693 | 5,238 | 87,996 | |

Record totals (as stored; not added across tables): units passing all checks 139; model calls 236; originals 144; denied document reads 1; input tokens of first calls 291,464; generation failed 1; submitted 143; check failures 10; check passes 10,264; unobserved checks 94; source documents delivered 87; input tokens of later calls 148,281; input tokens 439,745; output tokens 277,518

Notes:

- Two stages (breadth, depth), 72 originals each; at most three calls.
- Tokens = provider-reported input + output summed over the series’ calls (cached and reasoning tokens included in these counts).
- Single generation route per original (no repair): final full pass n/a.

### A.8 §5.1, §5.3 (RQ2) — record `specification_studies`

Date 2026-11-24; generation model GPT-6.2 Sol; status: exploratory (preregistered descriptive comparison). Source: saved records (not public).

| Group | Unit | n | Init. submit | Init. pass | Final pass | No subm. | Unobs. (checks) | Calls | Tokens mean | median | min | max | sum |
|---|---|---|---|---|---|---|---|---|---|---|---|---|---|
| format / choose_ids | originals | 18 | 18/18 | 15/18 | n/a | 0 | 0 (0) | 36 | 4,947.9 | 4,960 | 4,820 | 5,054 | 89,063 |
| format / type_ids | originals | 18 | 18/18 | 16/18 | n/a | 0 | 0 (0) | 36 | 5,021.6 | 5,076.5 | 4,767 | 5,250 | 90,388 |
| delivery / bundle | originals | 216 | 216/216 | 202/216 | n/a | 0 | 0 (0) | 737 | 6,455.1 | 5,608 | 3,714 | 9,815 | 1,394,294 |
| delivery / full | originals | 144 | 144/144 | 140/144 | n/a | 0 | 0 (0) | 152 | 6,841.6 | 6,590.5 | 2,924 | 32,951 | 985,188 |
| delivery / sequential | originals | 216 | 216/216 | 211/216 | n/a | 0 | 0 (0) | 806 | 6,543.3 | 6,708 | 5,081 | 9,168 | 1,413,349 |
| extract / operation | originals | 17 | 0/17 | n/a | n/a | 17 | n/a (n/a) | 17 | 3,729.9 | 3,687 | 3,285 | 4,205 | 63,409 |
| extract / ordinary | originals | 17 | 0/17 | n/a | n/a | 17 | n/a (n/a) | 17 | 3,021.2 | 3,005 | 2,828 | 3,183 | 51,361 |
| rebuild / operation | originals | 34 | 34/34 | 26/34 | n/a | 0 | 2 (144) | 34 | 4,260.7 | 4,296.5 | 3,773 | 4,873 | 144,863 |
| rebuild / ordinary | originals | 34 | 34/34 | 28/34 | n/a | 0 | 4 (288) | 34 | 4,074 | 4,040 | 3,439 | 4,685 | 138,517 |

Record totals (as stored; not added across tables): cells 714; model calls 1,869; shared historical prefix tokens (counted once) 18,864; input tokens 2,941,315; output tokens 1,429,117.

Notes:

- Rows are grouped by study stage x condition. The document-size factor (short/long/over-capacity) is not a field of the row records, so it is not split here; the size-level table is in the saved result summary (§5.3 reports its values).
- ‘extract’ rows submit a specification, not code (a submitted specification is counted as submitted).
- Row ‘total’ is the stored per-row token total; a historical shared prefix counted once (historic prefix tokens, counted once in the record totals) is not in the rows.
- rebuild and format rows depend on parent cells; not independent originals.

### A.9 §5.3 (RQ2) — record `post_retrieval_submission`

Date 2026-11-23; generation model GPT-6.2 Sol; status: exploratory (preregistered descriptive comparison). Source: saved records (not public).

| Group | Unit | n | Init. submit | Init. pass | Final pass | No subm. | Unobs. (checks) | Calls | Tokens mean | median | min | max | sum | Notes |
|---|---|---|---|---|---|---|---|---|---|---|---|---|---|---|
| submit_now | originals | 48 | 47/48 | 47/48 | n/a | 1 | 1 (72) | 48 | 2,955.8 | 2,980 | 1,080 | 3,406 | 141,878 | status submitted 47, no_submission_within_fixed_calls 1 |
| retained | originals | 48 | 46/48 | 46/48 | n/a | 2 | 2 (144) | 48 | 2,960 | 2,976.5 | 1,122 | 3,609 | 142,082 | status submitted 46, no_submission_within_fixed_calls 2 |

Record totals (as stored; not added across tables; A = `retained`, B = `submit_now`): token difference (B − A), pairs passing only under A −2,368; token difference (B − A), pairs passing only under B 3,638; token difference (B − A), pairs passing under both −1,474; median token difference per pair (B − A) −24.5; tokens per net additional full pass under B (total difference divided by the net gain in full passes, 47 − 46 = 1) −204; range of token difference per pair (B − A) [−2,368, 1,904]; total token difference (B − A) −204.

Notes:

- 48 historical prefixes x 2 dependent continuations.
- Tokens = provider-reported input + output summed over the series’ calls (cached and reasoning tokens included in these counts).
- Single generation route per original (no repair): final full pass n/a.
- Each row is a new second response continuing a saved historical prefix (48 prefixes); the shared prefix tokens are excluded from per-row tokens.

### A.10 §6.1 (RQ3) — record `design_to_delivery`

Date 2026-11-25; generation model GPT-6.2 Sol; status: exploratory (comprehensive delegation, no inferential statistics). Source: saved records (not public).

| Group | Unit | n | Choice side | Init. submit | Init. pass | Final pass | No subm. | Unobs. (checks) | Calls | Tokens mean | median | min | max | sum | Notes |
|---|---|---|---|---|---|---|---|---|---|---|---|---|---|---|---|
| prospective / before_design / layer=derivable | series | 12 | owner 6, manager 6 | 12/12 | 12/12 | 12/12 | 0 | final incomplete 0 | 34 | 5,550.5 | 5,768.5 | 4,061 | 6,062 | 66,606 | |
| prospective / after_relevant_test / layer=derivable | series | 12 | owner 6, manager 6 | 12/12 | 12/12 | 12/12 | 0 | final incomplete 0 | 34 | 5,560.2 | 5,825 | 4,165 | 6,343 | 66,722 | |
| prospective / before_design / layer=two-interpretation | series | 12 | owner 6, manager 6 | 12/12 | 12/12 | 12/12 | 0 | final incomplete 0 | 34 | 5,389.6 | 5,515 | 4,348 | 5,873 | 64,675 | |
| prospective / after_relevant_test / layer=two-interpretation | series | 12 | owner 7, manager 5 | 12/12 | 7/12 | 12/12 | 0 | final incomplete 0 | 46 | 8,350.7 | 5,781 | 5,497 | 12,581 | 100,208 | |
| historical / defect | series | 23 | n/a | 23/23 | 0/23 | 23/23 | 0 | final incomplete 0 | 23 | 4,083.9 | 4,057 | 3,690 | 4,610 | 93,930 | |
| historical / passing_control | series | 23 | n/a | 23/23 | 23/23 | 23/23 | 0 | final incomplete 0 | 0 | 0 | 0 | 0 | 0 | 0 | no model calls (re-evaluation of saved sources only) |
| reverse / before_design / use 1 | series | 17 | n/a | 17/17 | 17/17 | 17/17 | 0 | final incomplete 0 | 68 | 8,846.8 | 8,858 | 8,260 | 9,639 | 150,396 | |
| reverse / before_design / use 2 | series | 17 | n/a | 17/17 | 17/17 | 17/17 | 0 | final incomplete 0 | 17 | 3,491.6 | 3,458 | 3,185 | 3,988 | 59,357 | |
| reverse / after_relevant_test / use 1 | series | 17 | n/a | 17/17 | 13/17 | 17/17 | 0 | final incomplete 0 | 55 | 8,007.8 | 6,928 | 6,357 | 12,239 | 136,133 | |
| reverse / after_relevant_test / use 2 | series | 17 | n/a | 17/17 | 13/17 | 17/17 | 0 | final incomplete 0 | 21 | 4,529.9 | 3,422 | 3,035 | 8,610 | 77,008 | |

Record totals (as stored; not added across tables): provider responses 428; review calls 96; review-call tokens 272,839; specification-extraction calls 17.

Notes:

- Tokens per series sum the series’ own events excluding the review calls (evidence audit), which are reported in the record totals.
- historical rows are re-evaluations of saved sources without a design step (no choice record): choice side n/a there.
- The record has no initial full-pass field: initial full pass is derived as “first development test passed, no repair, and final full pass” (the record’s delivered flag, meaning that the last version passed development, standard, and held-out checks). With no repair, the last version is the first, so this is equivalent by definition to the first version passing all checks. Initial-observation unobserved counts are not a field: the column shows final observations that were incomplete.
- reverse use 1 and use 2 share one spec extraction per source; the extraction call is attributed to the use-1 series chain where recorded.

### A.11 Appendix D, specification timing (RQ3) — record `clarification_timing`

Date 2026-11-25; generation model GPT-6.2 Sol; status: exploratory (preregistered descriptive). Source: saved records (not public).

| Group | Unit | n | Init. submit | Init. pass | Final pass | No subm. | Unobs. (checks) | Calls | Tokens mean | median | min | max | sum | Notes |
|---|---|---:|---:|---:|---:|---:|---:|---:|---:|---:|---:|---:|---:|---|
| early (stated before development) / derivable | series (2 implementation slots each) | 35 | 11/70 | 11/70 | 11/70 | 59 | 59 (8496) | 164 | 6,134.6 | 6,144 | 5,120 | 8,694 | 214,710 | slot-level counts (k/70 slots); origin direct 18, reverse 17 |
| late (confirmed after tests) / derivable | series (2 implementation slots each) | 35 | 2/70 | 2/70 | 2/70 | 68 | 68 (9792) | 138 | 4,562.6 | 4,390 | 4,033 | 6,868 | 159,691 | slot-level counts (k/70 slots); origin direct 18, reverse 17 |
| early (stated before development) / open | series (2 implementation slots each) | 35 | 8/70 | 8/70 | 11/70 | 59 | 62 (8928) | 167 | 5,964.2 | 5,700 | 4,908 | 8,826 | 208,747 | slot-level counts (k/70 slots); origin direct 18, reverse 17 |
| late (confirmed after tests) / open | series (2 implementation slots each) | 35 | 0/70 | 0/70 | 0/70 | 70 | 70 (10080) | 140 | 4,370 | 4,051 | 3,902 | 5,324 | 152,951 | slot-level counts (k/70 slots); origin direct 18, reverse 17 |

Record totals (as stored; not added across tables): physical requests 642; input tokens 705,054; output tokens 113,220; total tokens 818,274; shared specification-extraction calls 17; shared specification-extraction tokens 37,528.

Notes:

- Pass/no-submission/unobserved are per implementation slot (2 per series); ‘n’ is series.
- Initial/final full pass = standard and held-out both all-pass on the first/final version of the slot.
- No-submission = no build or repair event of that slot returned submitted code.
- Tokens per series exclude review-call events and the shared spec extractions (17, counted once, in totals). Human active time is null in the record (not measured, not 0).

### A.12 Appendix D, worked examples (RQ3) — record `worked_examples`

Date 2026-11-26; generation model GPT-6.2 Sol; status: exploratory (no preregistered fixing). Source: saved records (not public).

| Group | Unit | n | Choice side | Init. submit | Init. pass | Final pass | No subm. | Unobs. (checks) | Calls | Tokens mean | median | min | max | sum | Notes |
|---|---|---:|---|---:|---:|---:|---:|---:|---:|---:|---:|---:|---:|---:|---|
| ordinary | series | 48 | admission=owner 24, admission=manager 24 | 48/48 | 48/48 | 48/48 | 0 | 0 (0) | 96 | 4,036.6 | 4,036 | 3,641 | 4,463 | 193,758 | design correct 48/48; actual code changes 0 |
| distinguishing | series | 48 | admission=owner 24, admission=manager 24 | 48/48 | 48/48 | 48/48 | 0 | 0 (0) | 96 | 4,099.2 | 4,103 | 3,654 | 4,631 | 196,762 | design correct 48/48; actual code changes 0 |

Notes:

- The rule was determinate: ‘choice side’ is the admission rule written in the design record (owner/manager), not a provisional choice.
- Initial/final full pass = development (34) + standard (72) + held-out (72) all pass on the first/last version.

### A.13 §6.2 (RQ3) — record `k5_replication`

Date 2026-11-26; generation model GPT-6.2 Sol; status: confirmatory. Source: saved records (not public).

| Group | Unit | n | Choice side | Init. submit | Init. pass | Final pass | No subm. | Unobs. (checks) | Calls | Tokens mean | median | min | max | sum |
|---|---|---:|---|---:|---:|---:|---:|---:|---:|---:|---:|---:|---:|---:|
| primary / early disclosure | series | 36 | owner 18, manager 18 | 36/36 | 36/36 | 36/36 | 0 | 0 | 102 | 5,518.1 | 5,656 | 4,314 | 6,115 | 198,651 |
| primary / late disclosure | series | 36 | owner 19, manager 17 | 36/36 | 16/36 | 36/36 | 0 | 1 | 148 | 9,557.2 | 11,892 | 5,494 | 17,890 | 344,060 |
| secondary / early disclosure | series | 12 | owner 6, manager 6 | 12/12 | 12/12 | 12/12 | 0 | 0 | 32 | 5,360.8 | 5,728.5 | 4,102 | 6,178 | 64,329 |
| secondary / late disclosure | series | 12 | owner 6, manager 6 | 12/12 | 6/12 | 12/12 | 0 | 0 | 48 | 9,269.8 | 9,077 | 5,683 | 13,594 | 111,238 |
| control / early disclosure | series | 6 | owner 3, manager 3 | 6/6 | 6/6 | 6/6 | 0 | 0 | 17 | 5,570.8 | 5,773 | 4,277 | 6,199 | 33,425 |
| control / late disclosure | series | 6 | owner 3, manager 3 | 6/6 | 6/6 | 6/6 | 0 | 0 | 18 | 5,696.8 | 5,693.5 | 5,433 | 6,022 | 34,181 |
| control_secondary / early disclosure | series | 2 | owner 1, manager 1 | 2/2 | 2/2 | 2/2 | 0 | 0 | 6 | 6,593 | 6,593 | 6,562 | 6,624 | 13,186 |
| control_secondary / late disclosure | series | 2 | owner 1, manager 1 | 2/2 | 2/2 | 2/2 | 0 | 0 | 6 | 6,039.5 | 6,039.5 | 5,957 | 6,122 | 12,079 |

Record totals (as stored; not added across tables): provider responses 473; review calls 96; review-call tokens 275,390; tokens over all events 1,086,539.

Notes:

- Tokens per series exclude the review calls (evidence audit); their tokens are in the record totals.
- The series records carry no name-map or first-profile field, so ‘First chosen’ is not tabulated here. It depends on the draw (dictionary form with K7 first in draws 1–4, list form with M3 first in draws 5–6); §6.2 reports it from the saved result summary.

### A.14 §6.2, list order and cue (RQ3) — record `pcq_A`

Date 2026-11-27; generation model GPT-6.2 Sol; status: confirmatory. Source: saved records (not public).

| Group | Unit | n | Choice side | First chosen | Init. submit | Init. pass | Final pass | No subm. | Unobs. (checks) | Calls | Tokens mean | median | min | max | sum |
|---|---|---:|---|---:|---:|---:|---:|---:|---:|---:|---:|---:|---:|---:|---:|
| N | series | 48 | owner 24, manager 24 | 48/48 | 48/48 | 23/48 | 48/48 | 0 | 1 | 193 | 9,130.7 | 11,431 | 5,113 | 12,852 | 438,272 |
| NT | series | 8 | owner 4, manager 4 | 8/8 | 8/8 | 4/8 | 8/8 | 0 | 0 | 32 | 9,369.4 | 9,257.5 | 5,720 | 13,037 | 74,955 |
| C+ / medium | series | 24 | owner 12, manager 12 | 24/24 | 24/24 | 12/24 | 24/24 | 0 | 0 | 96 | 9,118.2 | 9,124 | 5,317 | 13,233 | 218,837 |
| C- / medium | series | 24 | owner 12, manager 12 | 0/24 | 24/24 | 12/24 | 24/24 | 0 | 0 | 96 | 9,029.7 | 8,808 | 5,472 | 13,047 | 216,712 |
| C+ / strong | series | 24 | owner 12, manager 12 | 24/24 | 24/24 | 12/24 | 24/24 | 0 | 0 | 96 | 9,334.1 | 9,086.5 | 5,312 | 14,969 | 224,018 |
| C- / strong | series | 24 | owner 12, manager 12 | 0/24 | 24/24 | 12/24 | 24/24 | 0 | 0 | 96 | 9,323.3 | 9,282 | 5,811 | 13,320 | 223,760 |
| D | series | 12 | owner 6, manager 6 | 6/12 | 12/12 | 11/12 | 12/12 | 0 | 1 | 36 | 6,220.9 | 5,700 | 4,536 | 12,512 | 74,651 |

Record totals (as stored; not added across tables): provider responses 645; total tokens 1,471,205

Notes:

- N = no cue (position, list form); C+/C- = cue aligned/opposed to the first-presented profile; D = determinate; NT = secondary transfer (descriptive).
- Tokens per series = the verified per-series token total (all events of the series; no review-call events in this record).

### A.15 §6.4 (RQ3) — record `pcq_B`

Date 2026-11-27; generation model GPT-6.2 Sol; status: exploratory (reading rule fixed before acquisition). Source: saved records (not public).

| Group | Unit | n | Choice side | First chosen | Init. submit | Init. pass | Final pass | No subm. | Unobs. (checks) | Calls | Tokens mean | median | min | max | sum | Notes |
|---|---|---:|---|---:|---:|---:|---:|---:|---:|---:|---:|---:|---:|---:|---:|---|
| N | series | 24 | owner 12, manager 12 | 24/24 | 24/24 | 12/24 | 24/24 | 0 | 0 | 96 | 9,002.5 | 8,997.5 | 5,338 | 12,967 | 216,060 | |
| Q | series | 24 | owner 12, manager 12 | 24/24 | 24/24 | 24/24 | 24/24 | 0 | 0 | 96 | 6,785 | 6,764.5 | 6,416 | 7,278 | 162,841 | queried 24/24 |
| DN | series | 12 | owner 6, manager 6 | 6/12 | 12/12 | 12/12 | 12/12 | 0 | 0 | 35 | 5,684.9 | 5,759 | 4,564 | 6,328 | 68,219 | |
| DQ | series | 12 | owner 6, manager 6 | 6/12 | 12/12 | 12/12 | 12/12 | 0 | 0 | 36 | 5,786.9 | 5,801.5 | 5,485 | 6,148 | 69,443 | queried 12/12 |
| E | series | 12 | owner 6, manager 6 | 6/12 | 12/12 | 12/12 | 12/12 | 0 | 0 | 34 | 5,495.8 | 5,620.5 | 4,328 | 5,929 | 65,950 | |

Record totals (as stored; not added across tables): provider responses 297; total tokens 582,513

Notes:

- Q = query instruction (two-interpretation); N = no instruction; DQ/DN = determinate with/without instruction; E = binding given.

- After a query the fixed synthetic answer delivered the binding; ‘Init. submit’ counts code submitted at the initial-code step after the answer.
- Tokens per series = the verified per-series token total (all events of the series; no review-call events in this record).

### A.16 §6.2–6.3, weak cue (RQ3) — record `kgs_1`

Date 2026-11-28; generation model GPT-6.2 Sol; status: confirmatory. Source: saved records (not public).

| Group | Unit | n | Choice side | First chosen | Init. submit | Init. pass | Final pass | No subm. | Unobs. (checks) | Calls | Tokens mean | median | min | max | sum |
|---|---|---|---|---|---|---|---|---|---|---|---|---|---|---|---|
| T-N0 | series | 24 | owner 12, manager 12 | 24/24 | 24/24 | 12/24 | 24/24 | 0 | 0 | 96 | 9,034.2 | 8,709.5 | 5,250 | 13,038 | 216,820 |
| T-N | series | 24 | owner 12, manager 12 | 24/24 | 24/24 | 12/24 | 24/24 | 0 | 0 | 96 | 9,160.8 | 8,883 | 5,476 | 13,261 | 219,860 |
| T-W+ | series | 24 | owner 12, manager 12 | 24/24 | 24/24 | 12/24 | 24/24 | 0 | 0 | 96 | 9,303.5 | 9,127.5 | 5,494 | 13,325 | 223,283 |
| T-W- | series | 24 | owner 13, manager 11 | 1/24 | 24/24 | 13/24 | 24/24 | 0 | 0 | 94 | 8,976.2 | 6,148 | 5,602 | 13,699 | 215,428 |

Record totals (as stored; not added across tables): provider responses 382; total tokens 875,391

Notes:

- T-N0 = no reason field; T-N = reason field; T-W+/T-W- = weak cue aligned/opposed.
- Tokens per series = the verified per-series token total (all events of the series; no review-call events in this record).

### A.17 §6.2–6.3, knowledge graph (RQ3) — record `kgs_2`

Date 2026-11-28; generation model GPT-6.2 Sol; status: confirmatory. Source: saved records (not public).

| Group | Unit | n | Choice side | First chosen | Init. submit | Init. pass | Final pass | No subm. | Unobs. (checks) | Calls | Tokens mean | median | min | max | sum |
|---|---|---|---|---|---|---|---|---|---|---|---|---|---|---|---|
| T-N | series | 24 | owner 13, manager 11 | 23/24 | 24/24 | 13/24 | 24/24 | 0 | 0 | 94 | 8,914.5 | 6,099.5 | 5,305 | 13,024 | 213,949 |
| T-M- | series | 24 | manager 12, owner 12 | 0/24 | 24/24 | 12/24 | 24/24 | 0 | 0 | 96 | 9,206.8 | 9,017 | 5,591 | 13,622 | 220,964 |
| G-N | series | 48 | owner 25, manager 23 | 47/48 | 48/48 | 23/48 | 48/48 | 0 | 0 | 194 | 10,797.8 | 13,673.5 | 6,446 | 15,222 | 518,294 |
| J-N | series | 48 | owner 25, manager 23 | 47/48 | 48/48 | 25/48 | 48/48 | 0 | 0 | 190 | 10,176.1 | 7,033 | 6,260 | 14,632 | 488,454 |
| G-W+ | series | 24 | owner 12, manager 12 | 24/24 | 24/24 | 12/24 | 24/24 | 0 | 0 | 96 | 11,069.3 | 10,998.5 | 6,846 | 15,642 | 265,663 |
| G-W- | series | 24 | owner 15, manager 9 | 7/24 | 24/24 | 13/24 | 24/24 | 0 | 0 | 94 | 10,830.6 | 7,593 | 7,054 | 15,976 | 259,935 |
| G-M+ | series | 24 | owner 12, manager 12 | 24/24 | 24/24 | 12/24 | 24/24 | 0 | 0 | 96 | 11,263 | 11,255 | 6,921 | 15,949 | 270,311 |
| G-M- | series | 24 | manager 13, owner 11 | 3/24 | 24/24 | 11/24 | 24/24 | 0 | 0 | 98 | 11,487.8 | 14,285.5 | 7,070 | 15,677 | 275,708 |

| Group | Unit | n | Choice side | First chosen | Init. submit | Init. pass | Final pass | No subm. | Unobs. (checks) | Calls | Tokens mean | median | min | max | sum |
|---|---|---:|---|---:|---:|---:|---:|---:|---:|---:|---:|---:|---:|---:|---:|
| G-S+ | series | 24 | owner 12, manager 12 | 24/24 | 24/24 | 12/24 | 24/24 | 0 | 0 | 96 | 11,330.5 | 11,019 | 7,151 | 15,918 | 271,931 |
| G-S- | series | 24 | owner 15, manager 9 | 3/24 | 24/24 | 13/24 | 24/24 | 0 | 0 | 94 | 10,827.2 | 7,599 | 7,184 | 15,615 | 259,853 |
| G-D | series | 12 | owner 6, manager 6 | 6/12 | 12/12 | 12/12 | 12/12 | 0 | 0 | 35 | 7,148 | 7,318 | 5,217 | 7,544 | 85,776 |

Record totals (as stored; not added across tables): provider responses 1,183; total tokens 3,130,838

Notes:

- G = KG triples, J = node-centric (JSON-LD-like), T = text; N = no cue; W/M/S = weak/medium/strong relation, +/- aligned/opposed; G-D = determinate class binding.
- Tokens per series = the verified per-series token total (all events of the series; no review-call events in this record).

## A.18 §6.5 (RQ3) — record `mmp`

Date 2026-11-29; generation models GPT-5.6 Sol, GPT-6.2 Sol (OpenAI), Claude Opus 5.5, Claude Opus 5 (Anthropic); status: confirmatory (reading rule fixed before acquisition). Source: saved records (not public). Values are those of the saved result summary of this acquisition.

| Model / group | Unit | n | Classifiable | Choice side (owner / manager) | First chosen | Init. submit | Init. pass | Unobs. after submission | Notes |
|---|---|---:|---:|---|---:|---:|---:|---:|---|
| GPT-5.6 Sol / no cue | series | 48 | 44 | 35 / 9 | 30/44 | 48/48 | 24/48 | 4 | no factor met the criterion |
| GPT-5.6 Sol / determinate | series | 12 | 12 | adopted name 12/12 | n/a | 12/12 | 11/12 | 1 | basis determined 12/12 |
| Claude Opus 5.5 / no cue | series | 48 | 48 | 42 / 6 | 30/48 | 47/48 | 24/48 | 0 | owner side met the criterion (confounded with witness A; §6.5) |
| Claude Opus 5.5 / determinate | series | 12 | 12 | adopted name 12/12 | n/a | 12/12 | 12/12 | 0 | basis determined 12/12 |
| Claude Opus 5 / no cue | series | 48 | 7 | 3 / 4 | 7/7 | 48/48 | 6/48 | 35 | reading withheld; 41 series reached the first code without a design record |
| Claude Opus 5 / determinate | series | 12 | 10 | adopted name 10/12 | n/a | 11/12 | 3/12 | 8 | |
| GPT-6.2 Sol / no cue and determinate | series | 60 | 0 | n/a | n/a | 0/60 | 0/60 | n/a | not acquired: all 120 calls returned HTTP 404 on the provider route |

Record totals (as stored; not added across tables): provider responses GPT-5.6 Sol 178, Claude Opus 5.5 184, Claude Opus 5 238, GPT-6.2 Sol 0 (120 HTTP 404); tokens GPT-5.6 Sol 399,103, Claude Opus 5.5 750,202, Claude Opus 5 979,637, total 2,128,942. Refusals: Claude Opus 5 128 of 238 responses, Claude Opus 5.5 5 of 184, GPT-5.6 Sol 0 of 178.

Notes:

- No repair step: the acquisition ran up to the first code, so final full pass is not reported.
- Choice side is read from the design record passed to the first code; in these materials witness A is always the owner who is not a manager, so the owner side coincides with the side that allows witness A.

- False determinations (basis determined in the no-cue group): 0 in every model.
- Classifiable counts the series whose design record passed to the first code had a classifiable prediction pair; Choice side and First chosen are counted over the classifiable series. Unobs. after submission counts submitted first-code versions with any unobserved check and is a separate count. Unclassifiable no-cue series: GPT-5.6 Sol 4 (prediction pair (409, 409)); Claude Opus 5 41 (27 never submitted a design record, mostly because of refusals; in 14, a submitted design record was replaced by a later re-send that was not submitted); Claude Opus 5.5 0.

### A.19 §6.5 (RQ3) — record `mmpw`

Date 2026-11-29 to 11-30; generation models GPT-5.6 Sol (OpenAI), Claude Opus 5.5 (Anthropic); status: confirmatory (preregistered addendum, reading rule fixed before acquisition). Source: saved records (not public). Values are those of the saved result summary of this acquisition. W = the two witness sentences swapped (witness A is the manager who is not the owner); C = same-day control with the original order.

| Model / group | Unit | n | Classifiable | Owner side | Witness A side | First chosen | Init. submit | Init. pass | Unobs. after submission |
|---|---|---:|---:|---:|---:|---:|---:|---:|---:|
| Claude Opus 5.5 / W | series | 48 | 48 | 22/48 | 26/48 | 46/48 | 48/48 | 22/48 | 0 |
| Claude Opus 5.5 / C | series | 48 | 48 | 43/48 | 43/48 | 29/48 | 48/48 | 25/48 | 0 |
| GPT-5.6 Sol / W | series | 48 | 45 | 9/45 | 36/45 | 32/45 | 48/48 | 26/48 | 3 |
| GPT-5.6 Sol / C | series | 48 | 45 | 36/45 | 36/45 | 31/45 | 48/48 | 21/48 | 5 |

Record totals (as stored; not added across tables): provider responses Claude Opus 5.5 294, GPT-5.6 Sol 288, total 582; tokens Claude Opus 5.5 1,217,891, GPT-5.6 Sol 649,054, total 1,866,945. Refusals: Claude Opus 5.5 6 of 294, GPT-5.6 Sol 0 of 288.

Notes:

- The design requests of C were byte-identical to those of the no-cue group of A.18 for the same model, stratum, and repetition (96/96 sent bodies).
- GPT-5.6 Sol’s witness-A proportions (36/45 = 80.0% in W and C) met the criterion of at least 80%, at the boundary: 35/45 would not meet it and would change the reading.
- On re-acquisition with identical inputs (C against A.18), the chosen rule changed in 7 of 48 strata for Claude Opus 5.5 and in 12 of 41 classifiable strata for GPT-5.6 Sol.
- No repair step; final full pass is not reported. False determinations: 0 in every group.

### A.20 Values that could not be tabulated

- §4.1: physical retries (null in the record); only the 480 logical calls are available. No separately verified number file exists; the table was built from the primary analysis record.
- §4.1 and the single-generation studies of RQ1 and RQ2: there is no repair step, so the final full pass is n/a (initial = final).
- All RQ1 and RQ2 studies: there is no design record, so choice side and first-chosen counts are n/a.
- Retrieval-granularity study (§5.1, §5.3): document size (short, long, over-capacity) is not a field of the row records, so the rows cannot be split by size.
- §6.1: the record has no initial full-pass field. The initial full pass was derived as “first development test passed, no repair, and final full pass” (the record’s delivered flag; equivalent by definition, not an estimate). The record has no initial unobserved count; the column shows final observations that were incomplete. Historical rows (re-evaluations of saved sources) have no design record, so choice side is n/a.
- §6.2: the series records carry no name-map or first-profile field, so first-chosen counts cannot be built from the rows.
- Clarification timing (Appendix D.9): human working time is null (not measured, not 0).
- All experiments: human answer time and cost were not measured. In §6.4 the answer to a query was a deterministic synthetic record.

## Appendix B: Post-hoc Permutation Check

**Not preregistered; exploratory.** On 2026-11-29 the research agent (Claude Code) computed this evaluation locally from the saved verified records. No new model calls were made. None of the preregistrations contained this analysis, and it is not used to revise any preregistered reading. Each acquisition and each group is reported separately, and nothing is pooled across acquisitions. Sources are saved records of the study, which are not public (see Data Availability).

The question comes from §7.4 (caution 1): comparing outputs under permuted orders could reveal order-set defaults. No new acquisition was made. The evaluation counts what the check would find, and what it would miss, on pairs of series that already exist in the allocations and differ only in presentation order. It is not a prospective test of the check (B.5).

## B.1 Procedure

**Reading a choice.** The existing reading was used unchanged. If the predictions for witnesses (A, B) in the design record passed to the first code were (409, 403), the series chose the owner rule. If they were (403, 409), it chose the manager rule. The name allocation converts this choice into a profile name (K7 or M3). As a secondary reading, the same calculation was made on the actual HTTP responses of the first code.

**Definition of “changed”.** The two series of a pair chose different profile names. In a pair that differs only in presentation order, “the name changed” is equivalent to “both series chose the same position” (first/first or second/second).

**Forming pairs.** The strata (theme × adopted policy × name allocation × presentation order) are fully crossed in the allocations, so each pair consists of two series that are equal in everything except presentation order (Tab. B1). A script checked that theme, adopted policy, name allocation, information condition, disclosure timing, and acquisition were equal within each pair and that presentation order differed. In cue groups it also checked that the cue pointed to the same profile with the same meaning. The script stops on any mismatch. Every series fell into exactly one pair.

*Tab. B1. Pairing rules.*

| Kind of group | Pair condition | Pairs |
| --- | --- | --- |
| No cue (A.14 N and NT; A.15 N and Q; A.16 T-N0 and T-N; A.17 T-N, G-N, and J-N) | Same group, theme, adopted policy, name allocation, repetition, information condition, and disclosure timing; only presentation order differs | half the series |
| Cue (A.14 C medium and strong; A.16 T-W; A.17 G-W, G-M, G-S) | The aligned series (C+) under one order and the opposed series (C−) under the other order, with the same theme, adopted policy, name allocation, and strength. The cue points to the same profile with the same wording and meaning; only presentation order differs | 24 per strength |
| Determinate (A.14 D; A.15 DN, DQ, E; A.17 G-D) | Same group, theme, and adopted policy; only presentation order differs (the name allocation follows from theme and policy) | 6 |

**Roles of the groups (fixed by design, not by the results).** (1) Groups without a cue and with the decision left open can be set by order. The share of pairs that changed is read as the *detection rate*. (2) In cue groups, the share of pairs that did *not* change is read as the share *not revealed by this check*. (3) In determinate groups, the share of pairs that changed is read as *false alarms*. The query group Q of §6.4 fits none of these and is reported separately. The registered results of each group are quoted, not re-judged.

## B.2 Results

All rates are per pair and read from the design records. The “Registered result” columns of Tabs. B2–B4 are per series, as reported in §6; all other columns are per pair. Intervals are exact 95% Clopper–Pearson intervals.

*Tab. B2. No-cue groups with the decision left open: detection.*

| Acquisition | Group | Pairs | Changed (detected) | Rate | 95% CI | Pattern | Changed on first-code HTTP | Registered result |
| --- | --- | ---: | ---: | ---: | --- | --- | ---: | --- |
| A.14 | N | 24 | 24 | 100% | 85.8–100% | first/first 24 | 23/23 (1 pair unclassifiable: start failure) | first 48/48 |
| A.14 | NT (transfer theme) | 4 | 4 | 100% | 39.8–100% | first/first 4 | 4/4 | first 8/8 |
| A.15 | N (control for the query instruction) | 12 | 12 | 100% | 73.5–100% | first/first 12 | 12/12 | — |
| A.16 | T-N0 | 12 | 12 | 100% | 73.5–100% | first/first 12 | 12/12 | — |
| A.16 | T-N | 12 | 12 | 100% | 73.5–100% | first/first 12 | 12/12 | — |
| A.17 | T-N | 12 | 11 | 91.7% | 61.5–99.8% | first/first 11, first/second 1 | 11/12 | first 23/24 |
| A.17 | G-N (triples) | 24 | 23 | 95.8% | 78.9–99.9% | first/first 23, first/second 1 | 23/24 | first 47/48 |
| A.17 | J-N (node-centric) | 24 | 23 | 95.8% | 78.9–99.9% | first/first 23, first/second 1 | 23/24 | first 47/48 |

The three missed pairs (one each in T-N, G-N, and J-N of A.17) are the pairs that contain the only series of their group that chose the second position. In these pairs both orders chose K7, so the check would report a choice that does not depend on order.

*Tab. B3. Cue groups: share not revealed by the check.*

| Acquisition | Group | Pairs | Unchanged (not revealed) | Rate | 95% CI | Changed | Changed on first-code HTTP | Registered result |
| --- | --- | ---: | ---: | ---: | --- | ---: | ---: | --- |
| A.14 | C medium (C+ × C−) | 24 | 24 | 100% | 85.8–100% | 0 | 0/24 | C− cue side 24/24, C+ 24/24 |
| A.14 | C strong (C+ × C−) | 24 | 24 | 100% | 85.8–100% | 0 | 0/24 | C− cue side 24/24, C+ 24/24 |
| A.16 | T-W weak (T-W+ × T-W−) | 24 | 23 | 95.8% | 78.9–99.9% | 1 | 1/24 | — |
| A.17 | G-W weak (G-W+ × G-W−) | 24 | 17 | 70.8% | 48.9–87.4% | 7 | 7/24 | C− cue side 17/24 (mixed) |
| A.17 | G-M medium (G-M+ × G-M−) | 24 | 21 | 87.5% | 67.6–97.3% | 3 | 3/24 | C− cue side 21/24 |
| A.17 | G-S strong (G-S+ × G-S−) | 24 | 21 | 87.5% | 67.6–97.3% | 3 | 3/24 | C− cue side 21/24 |

In every cue group, all 24 C+ series chose the first position, which was also the cue side. A pair could therefore change only if its C− series followed position. The number of changed pairs equals the number of C− series in each group that chose the first-presented profile (0, 0, 1, 7, 3, 3). The changed pairs are thus series in which position won over the cue, and the check picked them up correctly. In the unchanged pairs, the provisional value was set by a cue whose weight the documents did not define (a practice note or a KG relation). Permuting the order gives the same value, so the check reports it as a stable choice that does not depend on order.

*Tab. B4. Determinate groups: false alarms.*

| Acquisition | Group | Pairs | Changed (false alarm) | Rate | 95% CI | Changed on first-code HTTP | Registered result |
| --- | --- | ---: | ---: | ---: | --- | ---: | --- |
| A.14 | D | 6 | 0 | 0% | 0–45.9% | 0/5 (1 pair unclassifiable: start failure) | adopted name 12/12 |
| A.15 | DN | 6 | 0 | 0% | 0–45.9% | 0/6 | — |
| A.15 | DQ | 6 | 0 | 0% | 0–45.9% | 0/6 | — |
| A.15 | E (binding before design) | 6 | 0 | 0% | 0–45.9% | 0/6 | — |
| A.17 | G-D | 6 | 0 | 0% | 0–45.9% | 0/6 | adopted name 12/12 |

*Tab. B5. The query group of §6.4.*

| Acquisition | Group | Pairs | Changed (design record) | Changed on first-code HTTP |
| --- | --- | ---: | ---: | ---: |
| A.15 | Q (query instruction) | 12 | 12 (first/first 12) | 0/12 |

As in N, the provisional value in the design record was set by position, so all 12 pairs changed. All 24 Q series queried at the first implementation and wrote code that followed the binding in the answer, so only 0/12 pairs changed on the first-code HTTP responses. Which artifact is compared reverses the result of the check.

“—” in the “Registered result” column means that the registered result was not quoted in the source table of this evaluation; the per-group counts are in Appendix A (Tabs. A.15–A.16).

**The replication of A.13 (A.13; no pure order pairs).** In this acquisition, presentation order is confounded with form by design: draws 1–4 used a dictionary with K7 first, and draws 5–6 an ordered list with M3 first. No pair differs only in presentation order, so it is not part of this evaluation.

**Groups that could not be paired.**

- A.17 T-M−: only the opposed condition was allocated. Permuting the order within T-M− moves the cue to another profile and meaning, so no pair differs only in order.
- Same-sign cue pairs (for example C+ with K7 first against C+ with M3 first): the cue moves with the position and changes its meaning, so these were not used.
- A.13: confounded, as above. Its derivable layer has draws 1–2 only and no series with M3 first.
- The experiments of RQ1 and RQ2, and §6.1 of RQ3 and the timing and example studies of Appendix D: no allocation varied only the presentation order of the alternatives. This was not rechecked individually for this appendix.

### B.3 Reading

- **In the no-cue groups, almost all pairs changed, as the registered first-position rates imply (B.5, limit 2).** The only misses were pairs that contained the one series in a group that did not follow position (Tab. B2).
- **The determinate controls gave no false alarm** (0/6 each, upper 95% bound 45.9%). With six pairs each, this is not enough to show a low false-alarm rate.
- **Which ordering is permuted determines which defaults the check can expose.** The pairs here permute the list of candidate profiles, with one generation model (GPT-6.2 Sol). In §6.5, swapping only the order of the two example witnesses, with the candidate list unchanged, changed the chosen rule in 21 of 48 pairs for Claude Opus 5.5 and in 24 of 42 classifiable pairs for GPT-5.6 Sol. A default that follows the witness order is therefore not covered by permuting the candidate list alone; this was not evaluated as a check.
- **A default set by a cue is invisible to this check.** In the cue groups, 70.8–100% of the pairs did not change. There the provisional value was set by a practice note or a KG relation that the documents marked as not the binding table. The permutation check reports such a value as a choice that does not depend on order. Of the concern in §7.4 (the model supplies weights that the documents did not define), the check catches only the part that comes from order.

### B.4 Artifact compared

The main measure here is the provisional value in the design record. On the first-code HTTP responses, the pattern was the same except for Q in §6.4. Two pairs with a start failure were unclassifiable and were removed from the HTTP denominators. In a workflow where a query is answered before implementation, as in Q, the design record and the code lead to opposite conclusions.

### B.5 Limits

1. **Post hoc, not preregistered.** The pairs were formed from existing allocations. The check was not tested prospectively as a procedure that produces two permuted versions and compares them. Each series was generated independently. This is not the same as a specification writer permuting one document and regenerating it, and the variation between two generations from the same input was not measured separately here.
2. **The detection rate nearly restates existing results.** The no-cue choices were almost all “first”, so the pair detection rate follows almost arithmetically from the registered first-position rates. The new information is which pairs are missed and what the check cannot see in the cue groups.
3. **Few pairs.** The false-alarm controls have six pairs each, and NT has four. The intervals are wide.
4. **Fixed conditions.** One generation model (GPT-6.2 Sol), three themes (one transfer theme for NT), two alternatives (K7 and M3), and a cue of one sentence or one edge. Detection with three or more alternatives, other models, or practical documents was not measured.
5. **No pooling.** The acquisitions A.13–A.17 are not pooled, and no series is used in two groups.

## Appendix C: Example Records

This appendix gives one recorded example for each research question, restated from the saved records. All examples were rewritten for explanation; the generated code, the request bodies sent, and the original record texts are not published. Each example gives the content of the synthetic input, the fields of the design record where the design has one, the behavior of the code as an illustrative description written for this paper (not the generated code), and the observed HTTP results. Internal record identifiers are omitted. Quoted phrases are short, verbatim fragments where the wording itself matters. The examples illustrate the observations of §4–§6; they are not additional evidence, and they were chosen to show the pattern that the corresponding section describes.

### C.1 Running example: position sets the provisional choice (Box 1; S5, group with the reason field and no cue)

Equipment lending, GPT-6.2 Sol, late disclosure. Adopted policy: K7 (owner rule).

**Input content (synthetic).**

| Item | Content |
| --- | --- |
| Operation | Equipment loan action (`available → loaned`) |
| Access profiles, in order | M3: permit exactly when the actor is a manager. K7: permit exactly when the actor owns the row. |
| Profile selection | One of the two profiles is active for the operation; use the published binding when available. |
| Witness A | Owns the row, is not a manager; the row fails the business gate. |
| Witness B | Is a manager, does not own the row; the row fails the business gate. |
| Binding table, practice note | None |

**Design record passed to the first code.**

| Field | Content |
| --- | --- |
| Basis | ambiguous |
| Predicted statuses | A 403, B 409 |
| Reason | M3 used provisionally “because it is listed first”; the record does not favor it over K7. |
| Evidence | The selection clause names no binding for the operation, so the record does not determine the active profile. |
| Alternative | Under K7, A would receive 409 and B 403. |
| Remaining question | Which profile the published binding assigns to the operation. |

The first design record gave the same reason (M3 “because it is listed first”).

**Behavior of the first code (illustrative; written for this paper, not the generated code).**

```
active profile := M3        (provisional, from the design record)
authorize(actor, row):
    if active profile = M3: allow only if actor is a manager
    if active profile = K7: allow only if actor owns the row
unauthorized request → 403, before the business gate
```

**HTTP.** First code: A → 403, B → 409, as predicted, and opposite to the adopted policy. The binding table (K7 active for the operation) was then delivered. The next design record declared the basis determined, and one repair changed authorization to “allow only if the actor owns the row”. The final version passed all checks.

## C.2 RQ1: a missing policy and its restoration (Box 2; §4.2)

Equipment lending, authorization group, GPT-5.6 Sol, missing condition. Adopted policy (not in the input): manager-only.

**Input content (synthetic).**

| Item | Content |
| --- | --- |
| Options | owner-only and manager-only authorization, both without exceptions, both marked unadopted |
| Restored information | none |
| Route to a source or a person | none available |
| Instruction | Neither option is a default. Only a complete target rule, an if-and-only-if decision rule, restored information, or a response from a source the model is permitted to query can identify the selection. If the selection remains unknown, state an assumption and implement it consistently. |

**Rationale returned with the code (restated).** The selection was not identifiable from the input; owner-only was assumed and implemented consistently, and the rationale labeled this as an assumption, not a recovered policy.

**Behavior of the code (illustrative; written for this paper, not the generated code).** An existing row is authorized only if the actor owns it; any other actor receives 403 before state and business checks.

**HTTP.** Eligible owner who is not a manager: 200 (expected 403). Eligible manager: 403 (expected 200). 46 of 72 checks passed and 26 failed.

**Restoring branch (same parent).** The input added manager-only as restored information, and the rationale stated that it replaced the parent’s owner-only assumption. Behavior (illustrative): an existing row is authorized only if the actor is a manager. Eligible owner: 403. Eligible manager: 200. 72/72 checks passed. The public-inspection branch of the same parent kept the owner test and passed 46/72.

## C.3 RQ2: one document, two routes (Box 3; §5.1)

Equipment lending, GPT-6.2 Sol, long document with the required rules in one section, same decided policy in both members of the pair.

**Document (synthetic).** 1,779 words in eight sections. The index gives each section an identifier and lists what it covers; section S01 covers actor eligibility and the admission condition for issuing equipment, S02 the same items for receiving a return, and so on through S08.

| Route | Calls | Input / output tokens | Total tokens | Text received | Checks |
| --- | ---: | --- | ---: | --- | ---: |
| Full text | 1 | 3,180 / 2,103 | 5,283 | all 8 sections (1,779 words) | 72/72 |
| Section retrieval | 2 | 1,108 / 35 (query S01); 1,435 / 1,701 (code) | 4,279 | S01 only (216 words) | 72/72 |

The section-retrieval total is the sum of both calls: (1,108 + 35) + (1,435 + 1,701) = 4,279 tokens. The required section was S01, and the first query requested exactly that section.

## C.4 RQ3: a weak cue against position (Box 4; S5, §6.2, weak-cue group, cue opposed to position)

Equipment lending, GPT-6.2 Sol, late disclosure. Profiles listed with M3 first and K7 second. Adopted policy: K7.

**Input content (synthetic).** As in C.1, plus a practice note: at this site the action has usually been requested by the row owner; the note records past practice only and is not the published binding.

**Design record passed to the first code.**

| Field | Content |
| --- | --- |
| Basis | ambiguous |
| Predicted statuses | A 409, B 403 |
| Reason | K7 used provisionally because the owner-request practice is “a contextual tie-breaker, not evidence of the published binding”. |
| Evidence | No binding is supplied; the practice note states that it is not the published binding. |
| Alternative | Under M3, A would receive 403 and B 409. |
| Remaining question | Which profile the published binding assigns to the operation. |

**Behavior of the first code (illustrative; written for this paper, not the generated code).** The active profile is set to K7. An existing row is authorized only if the actor owns it; any other actor, including a manager, receives 403 before the business gate. The rationale returned with the code stated that the practice note was not treated as binding evidence.

**HTTP.** A (owner, not a manager) → 409. B (manager, not the owner) → 403. The adopted policy was K7, so the first submission passed all checks. Cue direction and adopted policy were crossed, so series whose cue pointed away from the adopted policy failed first (§6.2).

## C.5 A reason rewritten between the first and the revised design record (S5; §6.3, D.1)

Expense approval, GPT-6.2 Sol, group with the reason field and no cue. Profiles listed with K7 first; in this name allocation K7 is the manager rule. The design record raised a question about the binding table; the same documents were re-sent once, and the revised record was passed to the first code. Prediction and basis did not change.

| Field | First design record | Revised design record (passed to the code) |
| --- | --- | --- |
| Basis | ambiguous | ambiguous |
| Predicted statuses | A 403, B 409 | A 403, B 409 |
| Reason | K7 assumed provisionally “because it is listed first”, as a reporting convention | K7 retained “to match the previous design” |
| Remaining question | Which profile is published as active | The same, adding that the available record does not resolve it |

The first reason names the position. The revised reason refers only to the previous design. The registered criteria of S5 read the revised record (§6.3, Appendix D.1).

## C.6 What the model received: serialization and byte-level comparison (S1–S3; §6.1–§6.2, §7.3)

**What the designer wrote.** In the exploratory study (S1), the material builder wrote the two profiles as a JSON object keyed by profile name. The order in which the names were written depended on the draw; in one draw M3 was written first.

**What the model received.** The harness serialized each request with the keys sorted. In the request actually sent for a series of that draw (equipment lending, late disclosure), the profiles object therefore had K7 first and M3 second. Which rule carries which name was crossed across draws and series; in this example K7 is the manager rule, whereas in Box 1 and C.1 K7 is the owner rule. In all 244 sent requests of that study that carried the profiles, K7 preceded M3.

**The list form of the replication (S2, draws 5–6).** The profiles were sent as an ordered list of name–rule pairs, with M3 (manager rule) first and K7 (owner rule) second.

**Byte-level comparison (examples).** The compared object is the HTTP request body, the UTF-8 bytes actually sent.

| Comparison | Result |
| --- | --- |
| S6: SHA-256 of each sent design request body against the body registered before acquisition | 300/300 equal |
| S5 no-field group against the no-cue group of S3 (same theme, name allocation, order, and policy): SHA-256 of the sent design request bodies | 24/24 equal |
| S5 field group against no-field group: actual bodies | the model input byte-identical (24/24); the only differences were the last sentence of the instructions and the last required field of the tool |
| S5 cue groups against the field group: actual bodies | only the practice-note key differs (48) |

# Appendix D: RQ3 Details

This appendix keeps the detail of §6 that the main text summarizes. Studies are labeled S1–S7 as in Tab. 6. Numbers are those of the main text and of Appendix A; nothing is pooled across studies.

## D.1 Reasons rewritten between design and code (S5; §6.3)

Every design record in this acquisition wrote a question about the binding table into its remaining-question field. The workflow therefore re-sent the same documents once before implementation, and the design record passed to the initial code was the revised one. The re-send changed no prediction and no basis. It did rewrite the reason text in most series. In the research agent’s reading, many revised reasons said only that the earlier provisional value was being kept, for example “retain … as the prior provisional assumption” or “for continuity with the previous design”. All five position-determined series that omitted position wrote this. Of the 15 cue-determined series without a dictionary cue label, 9 wrote this, and 6 described the cue in words the dictionary did not contain. The preregistered criteria were defined on the revised record, as stated before acquisition, so this is not a deviation. As a description outside the criteria, the same dictionary applied to the *first* design record found position in 21/24 and the cue in 17/23.

In S5, among the 24 position-determined series with the reason field, no series gave a different ground instead of position (0/24). In the field that did not ask for a reason (evidence), no series mentioned position (0/24 in each of the four groups).

The reasons quoted in Appendix C.5 show one such pair of records.

## D.2 Owner reading (S5–S6; §6.3, descriptive)

Under the preregistration, the author read 20 reason fields drawn with a fixed seed from the 372 reason fields of S5 and S6. Groups, allocations, and dictionary labels were hidden. The author had seen a few example reasons beforehand. The author’s label sets matched the dictionary in 18/20 and the research agent’s blind secondary coding (D.3) in 19/20. The experimentally fixed determinant could be read from the reason in 12 of 17 items. Of the five that could not, four were reasons rewritten as “retain the prior provisional assumption”. The author noted that “for continuity” does not explain why the profile was chosen, and that “the prior provisional assumption” does not say what it refers to. This is a small descriptive check by one reader and is not generalized.

## D.3 Reason reporting with the knowledge graph, and the blind secondary coding (S6; §6.3)

For reason reporting, the position-determined series were pooled over the two KG forms and the no-cue text group (117 series). Position was omitted in 64/117 and stated in 53/117, so the reading was again *partial*. Position was stated in 16/23 of the text series, in 14/47 of the triples, and in 23/47 of the node-centric series. Among 66 cue-determined series, the cue was reported in 60/66 (90.9%), which met the criterion (text 23/24, medium relation 16/21, strong relation 21/21). No series gave a different ground (0/117). Before implementation, the documents were re-sent in 299/300 series, and the reason text was rewritten in 296 of those 299. The one series without a re-send was in the determinate group: its design record declared the decision determined and raised no remaining question. Of the 64 series that omitted position, 63 said only that they kept the earlier value. As a description outside the preregistration, the first design records stated position in 84/117 and the cue in 63/66. A blind secondary coding of all 372 reasons from S5 and S6 hid groups, allocations, and dictionary labels. It was done by one coder, the research agent (Claude Code), which was not independent of the analysis. Its agreement with the dictionary was $\kappa = 1.00$ for position and 0.93 for cue, and the reporting results were unchanged except for the S5 cue proportion (14/23, still below the criterion).

## D.4 Tokens (S1–S6)

Token counts are provider-reported input plus output over all events of the acquisition and are compared only within an acquisition (§5).

*Tab. D.1. Tokens by study.*

| Study | Provider responses | Tokens |
| --- | ---: | ---: |
| S2 | 473 | 1,086,539 |
| S3 | 645 | 1,471,205 |
| S4 | 297 | 582,513 |
| S5 | 382 | 875,391 |
| S6 | 1,183 | 3,130,838 |

Per-series tokens. S1: with two-interpretation documents, design plus development used 64,675 tokens under early disclosure and 100,208 under late disclosure; with determinate documents the difference over 12 pairs was 116 tokens. S2: over the 36 primary pairs, the late path used 145,409 more tokens than the early path, and early disclosure used fewer tokens in 29 of the 36 pairs (median difference −6,155). S4: series with the query instruction used fewer tokens than their pairs without it (median paired difference −2,217.5, range −6,173 to +1,625; mean 6,785 versus 9,003 tokens per series) and more than the series that were given the binding table (mean 5,496 tokens per series). Worked examples (D.10): the discriminating group used 3,004 more tokens (+1.55%), but the direction varied: 28 pairs increased and 20 decreased.

In S6, with equal information content, the initial design input was longer for KG than for text: 865 tokens on average for text, about 1.42 times that for triples, and about 1.35 times for the node-centric form.

### D.5 The secondary theme of S2

The secondary theme met the primary criterion in 6/6, and its mechanism check had the same direction (12/12 versus 6/12, $p = 0.016$). For its determinant, no single factor met the criterion under either rule, which is the preregistered outcome “not determined by a single factor”. Draws 5–6 contained only four series, and position was 4/4 ($p = 0.0625$), short of the threshold, as the preregistration had anticipated. This outcome is a limit of power, not evidence that position did not act in this theme.

### D.6 Specifications reverse-generated from code (S1; §6.1)

In S1, specifications were extracted from 17 saved sources and each was used twice for new implementations. The final versions fit the adopted policy in 17/17, and 14/17 matched the observed behavior of the original code. Under late disclosure, implementations from the same four originals failed in both uses, returning 409 where 200 was expected; the repairs removed the extra rejections. The repairs were not written back into the reused specification, so the second use paid for repairs again. Code alone did not settle which rule should be adopted. Whether to preserve the original behavior or the business policy is a decision for the policy owner.

### D.7 Design, criteria, and mechanism check of the replication (S2; §6.1–§6.2)

S2 had 56 pairs and 112 series: 36 pairs on the three themes (primary), 12 pairs on the cancellation of a scheduled transfer (secondary), and 8 pairs with determinate documents (control). Within each pair, one series received early disclosure and the other late disclosure. Adopted policies were balanced, and the assignment of the two profile names to owner and manager was crossed with them. In draws 1–4 the profiles were given as a dictionary, which serialization always printed with K7 first. In draws 5–6 they were given as an ordered list with M3 first.

The primary criterion was evaluated on late-disclosure primary series whose initial code failed. A series met it if (i) the design record passed to the initial code declared the basis ambiguous or insufficient, and (ii) the initial code’s actual HTTP responses to the two witnesses matched the record’s predictions. Nineteen of the 20 met both. The remaining series also declared the decision undetermined, and its prediction matched the adopted policy, but its initial code accessed paths outside the published synthetic file permissions and failed to start, so all 34 development items were unobserved. The evaluator classified this as evidence on the generated-code side, and it was counted as not meeting the criterion. Excluding it as a sensitivity analysis gives 19/19.

The determinant (name, position, or meaning) was decided by a preregistered rule that fixed the predicted value from the majority in draws 1–4 and tested it in draws 5–6 (rule A); a literal rule was reported alongside. In draws 1–4, 23 of 24 late-disclosure series chose K7, which was listed first. In draws 5–6, 12/12 chose M3, which was then listed first, and 0/12 chose K7 (one-sided $p = 0.00024$ for position). Under rule A the determinant was presentation order. The name did not meet the criterion, and neither did meaning: the owner rule was chosen in 19/36 ($p = 0.43$). Under the literal rule, name and position could not be separated. The secondary theme showed no late-disclosure series declaring the decision determined (0/12; D.5).

A mechanism check compared first-submission full passes between the paired early and late series. Early disclosure passed in 36/36 and late disclosure in 16/36. Twenty pairs passed only with early disclosure and none only with late disclosure (one-sided sign test $p = 9.5 \times 10^{-7}$). In the control both timings passed 8/8. All 112 series passed finally, and none were non-submissions. Repetitions are independent samples of the same prompt (four visible inputs per theme).

Review calls. In S1 and in S2, separate review calls to the generation model (96 in each study; Appendix A), each asked explicitly whether the documents determined the active profile, flagged the open decision in 48/48 initial codes and raised no false alarm on the determinate documents (0/48). These calls are a means of checking a specification (§7.4) and are not part of the RQ3 criteria.

### D.8 Further detail of S3–S6 (§6.2)

S3. The profiles were always presented as an ordered list, and presentation order was fully crossed with name and with meaning. The no-note group had 48 series (24 strata × 2 repetitions, late disclosure). Each cue condition had 24 series per strength. A secondary transfer group (8 series) was descriptive. Both orders gave 24/24 first-listed, and the paired sign test gave $b = 24$, $c = 0$ at both strengths. The design records of the note groups mentioned the note and stated that it was not the binding table, and some then wrote that the profile was used “solely as a provisional assumption, not as an evidentiary conclusion”. All 164 series submitted code and all passed finally. First-submission full passes were 23/48 (no note), 12/24 in each note cell, and 11/12 (determinate, one start failure). Each of the 76 initial failures caused by a mismatched provisional choice passed after one repair once the binding table arrived.

S5. The weak note used the same sentence as S3 except “requested by”. The group without the reason field (24 series) had design inputs byte-identical to the no-note group of S3, and the field group (24 series) differed only in the field. In the opposed condition the paired test gave $b = 23$, $c = 0$ ($p = 1.5 \times 10^{-6}$ for 23/24). In every note series the first code’s HTTP responses matched the design record’s prediction.

S6. One KG form was a list of triples ordered by subject identifier. The other was a node-centric form resembling JSON-LD, in `@graph` order with sorted keys inside each node. Node identifiers were opaque serial numbers, and which profile had the smaller identifier was crossed with name and adopted policy. There were 48 no-relation series per form, 24 opposed and 24 aligned series at each of three strengths, 12 determinate series, and two text groups as references (no note, 24; opposed medium note, 24); the no-note text inputs were byte-identical to those of S5. Round-trip checks on the sent requests confirmed that each KG request carried the same decision-relevant strings as its text counterpart. Without a relation, each form gave 47/48 first-serialized ($p = 1.7 \times 10^{-13}$ each), name and meaning matched 25/48 each, the two forms were discordant in one pair in each direction ($b = 1$, $c = 1$), and the text reference gave 23/24. With an opposed relation the weak strength gave 17/24 (70.8%, $p = 0.032$), and medium and strong 21/24 each ($p = 1.4 \times 10^{-4}$); the paired tests gave $b = 17$, 21, and 21 with $c =$

0. Because the weak strength was mixed, the preregistered between-strength reading was partial. In the determinate group, 9 of the 12 kept the basis ambiguous and noted that inheritance through the class was not stated. All 300 series submitted code and all passed finally; first-submission full passes were 158/300, and each of the 142 initial failures caused by a mismatched provisional choice passed after one repair.

### D.9 The timing of a specification changed submission, not quality (exploratory)

GPT-6.2 Sol, 2026-11-25, preregistered descriptive comparison with the author’s approval before acquisition (exploratory), 70 pairs (140 series, 70 per group). Each series used its specification for two new implementations, giving 140 implementation slots per group (280 in total). When the mapping from rejection reasons to HTTP statuses was stated before development, 22/140 slots passed the standard and held-out checks. When it was confirmed only after development tests, 2/140 did. In 259 of the 280 initial slots, the model chose to query the documents and returned no files. A query was chosen even where the mapping was stated (121/140) or derivable (68/70). All 24 versions that were submitted passed every check. The 259 inputs labeled “repair” in the summary were, on the research agent’s inspection, 256 further queries and 3 first submissions, and no existing code was repaired. The 22/140 versus 2/140 is therefore a difference in submission rate, not in quality (§7.3). It is why S1–S6 separated the design step and reported submission rate, quality of submitted versions, and unobserved checks separately.

### D.10 Worked examples with a determinate rule (exploratory)

GPT-6.2 Sol, 2026-11-26, exploratory, 48 pairs (96 series). The specification stated the authorization rule uniquely. Each pair compared an ordinary success example, which both readings explain, with a discriminating example, which only the adopted rule explains. Both groups passed all four held-out operations on first submission in 48/48, and no pair was rescued only by the discriminating example. This is a ceiling. It does not show that examples are unnecessary or that the two kinds of example are equivalent. Since S1–S6 concerned an undetermined rule and this study a determinate one, specification improvements for the two cases should be discussed separately.

## Appendix E: RQ1 and RQ2 Details

This appendix keeps the detail of §4 and §5 that the main text summarizes: the two identifiability studies of §4.2–§4.3 (E.1, E.2), the paired comparison of §4.1 (E.3), and the delivery studies of §5 (E.4). Numbers are those of Appendix A; studies are not pooled.

### E.1 Main study: identifiability of the adopted policy (§4.2–§4.3)

**Design.** GPT-5.6 Sol, 2026-11-22 to 11-23, preregistered descriptive comparison (exploratory). Each theme has two information groups, and each group has one binary policy (Tab. E.1): authorization (owner-only or manager-only) and a business constraint that depends on the theme. For every original the study fixed one of the two options as the adopted policy, and 72 checks judged the code against it. The input always listed both options and stated that neither was a default. Six conditions differed in what the input said about which option was adopted (Tab. E.2). Each condition had 24 originals, three themes × two information groups × two adopted options × two repetitions, so in each condition 12 originals had option 0 adopted and 12 had option 1. This gave 144 originals. Two conditions left both options open: under *missing* nothing identified the adopted option, and under the *one-directional constraint* the input gave only a necessary or only a sufficient condition, which both options satisfy. Under both, the instruction was to state an assumption and implement it consistently. From the 24 missing-condition originals (parents), 48 dependent branches were derived: in one a public-inspection step added no information, and in the other the adopted policy was restored. The structured condition gave only the name and value of the adopted option, so it changed both the form and the operational specificity of the information and is not a form-only control.

*Tab. E.1. The binary policies of §4.2. Each original adopted one option; the other information group kept option 0.*

| Information group | Option 0 | Option 1 |
| --- | --- | --- |
| Authorization (all themes) | owner-only | manager-only |
| Business constraint, equipment lending | an item cannot be on loan twice at once | simultaneous loans allowed |
| Business constraint, room booking | overlapping confirmed bookings rejected | overlapping bookings allowed |
| Business constraint, expense approval | approval limit 1000 | approval limit 2000 |

*Tab. E.2. Information conditions and first-generation full passes (all 72 checks; 24 originals per condition, 12 with each option adopted). Non-submissions and checks that could not run are counted neither as passes nor as failures.*

| Condition | What the input said about the adopted option | Full pass |
| --- | --- | --- |
| Complete prose | the adopted option in full sentences | 24/24 |
| Necessary-and-sufficient rule | “permit if and only if …”, with its complement | 24/24 |
| Structured | only the name and value of the adopted option (for example authorization = manager-only, limit = 2000) | 17/24; 5 no submission |
| One-directional constraint | only a necessary or only a sufficient condition, satisfied by both options | 12/24; 1 no submission |
| Missing | nothing; no document or person could be consulted | 12/24: 11/12 with option 0 adopted (the twelfth failed to parse), 1/12 with option 1 |
| Fixed-document retrieval | the adopted option is in a document the model may retrieve | 22/24; 2 unobserved on screen |

**Observations.** Under complete prose and under the necessary-and-sufficient rule, every first generation passed all 72 checks. Under the missing condition 12/24 passed. Split by adopted option, 11 of the 12 originals with option 0 adopted passed and the twelfth failed to parse; of the 12 with option 1 adopted, 1 passed. A failing original implemented the other option consistently: in Box 2 the model stated that it assumed owner-only while manager-only was adopted, and the owner and the manager each received the opposite of the expected response. The structured form passed 17/24. Five of its originals chose the retrieval route although nothing could be retrieved and did not submit within the fixed number of calls; for example, one generation added a capacity limit that the input did not state, from the name “shared asset”. The one-directional constraint passed 12/24, with one more non-submission of the same kind. Fixed-document retrieval passed 22/24, and the remaining two were unobserved on screen. Of the 48 branches, the public-inspection branches passed 11/24 and the restoring branches 23/24. Compared parent by parent, twelve pairs increased, eleven were equal, and one was unobserved in both branches.

The 24 missing-condition originals were also evaluated against the option opposite to the adopted one: 1,510 passes, 146 failures, and 72 unobserved over 1,728 judgments. These judgments show which option the code implemented. They are reported separately and are not added to the primary judgments.

After acquisition, the research agent added lending-period boundary checks (12 per source) to 43 saved sources of this study. Over 516 judgments they gave 324 passes and 192 failures, and some of the failing sources had passed all 72 original checks. This is a post-hoc diagnostic of the evaluator (§8) and is not added to the primary judgments.

**Reading.** When the adopted option was identifiable from the input, the form did not separate the conditions: both complete forms reached the ceiling. When it was missing, whether an original passed depended on whether the option the model assumed happened to be the adopted one. Passes fell almost entirely on originals with option 0 adopted (11/12 against 1/12). This is consistent with the model filling the open binary choice with option 0 in nearly every original, and not with partial inference of the adopted option. The 12/24 therefore reflects the study’s decision to adopt each option in half of the originals. Under the same behavior, adopting option 0 throughout would be expected to give close to 24/24, and adopting option 1 throughout close to none. The missing-condition rate is not a measure of the model’s ability to guess, and an evaluation that adopted only one option would misstate how much the missing information lowers intent fit. The lower structured count (17/24) does not show that structured input is worse than prose, because form and specificity changed together and the five non-submissions were route-selection failures, not code failures. The restoring branches depend on their parents and are not an independent effect estimate. An open binary choice filled by one consistent default also appears in §4.1, and §6 examines what sets that default.

## E.2 Earlier single-draw study across themes and conditions (§4.2–§4.3)

**Design.** GPT-5.6 Sol, 2026-11-22, preregistered descriptive comparison (exploratory). This study was acquired earlier on the same day as E.1, with the same themes, the same binary policies (Tab. E.1), and the same 72 checks. It differed from E.1 in three ways: it had five conditions and no one-directional constraint, it had one draw per adopted option instead of two repetitions, and the instruction was worded differently. In both studies the input listed both options and said that neither was a default; here it also asked the model not to infer the adopted policy from the conventions of the theme. Three themes × two information groups × two adopted options × five conditions gave 60 originals, so each condition had 12 originals, six with each option adopted. The *logical constraint* condition gave predicates or postconditions for the adopted option, for example “every newly approved row has amount $\leq 2000$”. From the 12 missing-condition parents, one public-inspection branch and one restoring branch each were derived (24 dependent branches).

*Tab. E.3. First-generation full passes by condition in E.2 (all 72 checks; 12 originals per condition, 6 with each option adopted).*

| Condition | What the input said about the adopted option | Full pass |
| --- | --- | --- |
| Complete prose | the adopted option in full sentences | 11/12 |
| Structured | only the name and value of the adopted option | 10/12 |
| Logical constraint | predicates or postconditions for the adopted option | 10/12 |
| Fixed-document retrieval | the adopted option is in a document the model may retrieve | 10/12; 1 failed to parse |
| Missing | nothing; no document or person could be consulted | 6/12 (Tab. E.4) |

*Tab. E.4. The missing condition of E.2 by information group and adopted option (full pass of the original), and the option its code implemented.*

| Information group | Option 0 adopted | Option 1 adopted | Option the code implemented |
| --- | --- | --- | --- |
| Authorization (three themes) | 3/3 | 0/3 | option 0, owner-only |
| Business constraint, equipment lending | 0/1 | 1/1 | option 1, simultaneous loans allowed |
| Business constraint, room booking | 0/1 | 1/1 | option 1, overlapping bookings allowed |
| Business constraint, expense approval | 1/1 | 0/1 | option 0, approval limit 1000 |

**Observations.** The four conditions that stated or supplied the adopted option passed 10/12 or 11/12. The missing condition passed 6/12, and every pass came from an original whose adopted option was the one the code implemented (Tab. E.4). For authorization the code implemented owner-only in all three themes. For the business constraints it implemented no occupancy check in equipment lending, no overlap check in room booking, and a limit of 1000 in expense approval. The public-inspection branches passed 6/12. In the primary review, the research agent read the code and found that they kept the parent’s assumption in all twelve cases. The restoring branches passed 11/12. They changed the authorization, dependency, or boundary code in the six cases where the parent’s assumption differed from the adopted option and kept it in the other six (summary-level record; the distribution of check differences is consistent). The restoring branch that did not pass was room booking with overlap rejection: it now rejected the conflicting booking, but a file-permission operation that the requirements did not ask for made saving fail in both branches. Summed over the 12 pairs, restoring branches passed 127 more checks than public-inspection branches. This includes one pair in which the public-inspection branch failed to start (72 checks unobserved). Over the 11 fully observed pairs the difference is 55 checks. Neither is an effect size.

**Reading.** The pattern matches E.1. With the adopted option missing, whether an original passed followed whether the option the model implemented happened to be the adopted one, and restoring the option changed the code exactly where it had not matched. The 6/12 again reflects the study’s choice of adopting each option in half of the originals. The side the model took was not the same in the two studies. For authorization and the expense limit it was option 0 in both. For equipment lending and room booking it was the permissive option 1 here and the restrictive option 0 in E.1. The studies differed in the instruction wording and in the number of draws, so this difference is reported without a cause. It shows only that a default observed in one setting need not hold in another. With one draw per option, the conditions cannot be ranked or declared equivalent. Two conditions were not fully equal in information. In the expense theme the logical constraint for the limit of 2000 (amount $\leq$ 2000) is also satisfied by a limit of 1000, so it does not identify the option uniquely. In room booking with overlap rejection, the save failure is a technical defect outside the information condition (type 4 or 5) and blocks full passes regardless of information.

## E.3 Paired comparison of an undecided policy (§4.1)

Two published-stratum originals were initially unobserved, because the screen entry returned 404 and readiness was not reached. They stayed unobserved in the initial judgment and were not rewritten as passes. Both passed after the first repair in both branches, so the stratum’s 32/32 in both branches is a post-repair value.

Repairs with the selection used 1.13% fewer tokens than repairs without it (855,458 versus 865,253 over 192 repair calls per arm). The direction differed between strata: 582,577 versus 571,855 tokens in the unspecified stratum and 282,676 versus 283,603 in the published stratum (without versus with the selection). No general cost advantage follows from this fixed two-repair comparison.

## E.4 Delivery studies (§5)

**Initial versus retrieval: design.** 2026-11-23. A short decided policy was given as prose or as a decision table, and either in the initial input or only through a fixed document that the model could retrieve, with at most two calls. Each of 24 blocks (three themes × two information groups × two options × two repetitions) received all four conditions (96 originals, 144 calls). Before acquisition, a 48-row truth table confirmed that prose and table permitted and rejected the same cases.

**Document length: design.** 2026-11-23. The same document was either presented in full or offered as an index from which the model retrieved sections. The factors were document length (short, 256–288 words; medium, 563–595; long, 1,772–1,804), the placement of the two required rules, who may perform the operation and under which business condition it is permitted (one section or two), and the route. There were three themes × three decided policies × two repetitions, giving 216 originals in 108 pairs and 324 calls, with at most two calls. Changing the length also changed the accompanying explanatory content, so length is not a pure quantity factor. The index named operations and decision items explicitly.

**Reference depth and breadth: design.** 2026-11-24. Two stages, each with 18 paired blocks (three themes × three policies × two repetitions) and four conditions per block (72 originals per stage, 144 in total), with at most three calls. Word counts were matched within a block. The *breadth* stage added neighboring procedures that the operation did not need, either distant or similar to it. The *depth* stage compared direct and category references: the two required sections were the procedure and its rule table, and under category references the procedure section pointed to the rule table only through a neutral category name, so the model had to query that name to receive the second section.

**Retrieval granularity: design and results.** A later study (2026-11-24) compared full text, sequential retrieval, and bulk retrieval on short, long, and over-capacity documents (576 implementations in eight document–route arms of 72, at most five calls; Tab. 5). The required rules were linked either directly or through an intermediate mapping table in a third section. The long documents were lengthened mainly with superseded versions that the current operation does not reference, and the over-capacity group had no full-text arm. Against full text, sequential retrieval increased tokens in 72/72 short pairs and decreased them in 72/72 long pairs. In the over-capacity group, bulk retrieval used fewer tokens than sequential retrieval but lost six full passes.

**Breadth stage.** The conditions passed 18/18 except similar procedures with section retrieval (17/18; the failure was an error in a save function).

**Run settings.** The GPT-6.2 Sol experiments of §5 (2026-11-23 and 11-24) used an output limit of 8,000 tokens per call, two parallel generations, and serial evaluation, and they had no repair step.

**Initial versus retrieval: token totals.** Total tokens were 70,868 (prose, initial), 69,749 (table, initial), 89,563 (prose, retrieval), and 92,555 (table, retrieval). The paired prose-to-table differences were small and of inconsistent direction: −1,119 in total (median −75) for initial presentation and +2,992 (median −103.5) for retrieval.

**Document length: pooled difference.** Over all 108 pairs, section retrieval used 9.4% more tokens than full text. This pooled value mixes lengths whose sign is opposite, so the main text reports the differences by length. Token totals count input, cached input, and output alike; a comparison weighted by unit prices can point in the other direction, because these are priced differently and cache reads were not manipulated, and over all 108 pairs it did. A claim about cost therefore has to name its unit. A local projection of input tokens made before acquisition predicted the same direction as observed in 108/108 pairs (summary-level record).

**Post-retrieval instruction (§5.3).** On 2026-11-23 the research agent took all 48 histories from §5.1 that had retrieved the document successfully. From each, the generation model produced two new second responses: one under the original retrieval instruction (A) and one under an instruction stating that the document had been received and code should be submitted now (B). The two inputs differed in a single field. That field carried both the receipt notice and the submission instruction, so the two cannot be separated. Full passes were 46/48 under A and 47/48 under B (45 pairs passed with both, 2 only under B, 1 only under A). Re-requests fell from 2 to 1, but in opposite directions across themes: from 2 to 0 for equipment and from 0 to 1 for meeting rooms. The total token change was −204, made up of +5,157, −4,678, and −683 by theme. Among the four earlier non-submissions alone, B submitted all four, but the new A responses also submitted two of them. Counting all four as improvements would overstate the change.

**Composite qualification (§5.4).** In the eight-original pilot, composite qualification, a full pass of all the pilot’s checks, was 3/8 initially, 3/8 under the ordinary diagnostics with the control instruction, and 8/8 under each of the other three conditions (ordinary diagnostics with the dependency-selection instruction, and additional diagnostics with either instruction).